\RequirePackage{fix-cm}
\documentclass[10pt,letterpaper]{article}

\usepackage[T1]{fontenc}
\usepackage{arxiv}
\usepackage{times}
\usepackage{natbib}
\setcitestyle{numbers,square,comma}
\usepackage{amsmath,amsfonts,bm}
\def\mA{{\bm{A}}}
\def\mB{{\bm{B}}}
\def\mE{{\bm{E}}}
\def\mH{{\bm{H}}}
\def\mL{{\bm{L}}}
\def\mU{{\bm{U}}}
\def\mW{{\bm{W}}}
\def\plaineqref#1{\ref{#1}}
\def\sF{{\mathbb{F}}}
\def\vb{{\bm{b}}}
\def\vc{{\bm{c}}}
\def\ve{{\bm{e}}}
\def\vg{{\bm{g}}}
\def\vh{{\bm{h}}}
\def\vpi{{\bm{\pi}}}
\def\vpsi{{\bm{\psi}}}
\def\vq{{\bm{q}}}
\def\vr{{\bm{r}}}
\def\vs{{\bm{s}}}
\def\vu{{\bm{u}}}
\def\vv{{\bm{v}}}
\def\vx{{\bm{x}}}
\def\vy{{\bm{y}}}
\def\vzero{{\bm{0}}}
\def\vz{{\bm{z}}}

\usepackage{amssymb}
\usepackage{algorithm}
\usepackage{algpseudocode}
\usepackage{needspace}
\usepackage{placeins}
\usepackage{booktabs}
\usepackage{graphicx}
\usepackage{xcolor}
\usepackage{tikz}
\usetikzlibrary{arrows.meta}
\usepackage{multirow}
\usepackage{microtype}
\usepackage[hidelinks]{hyperref}
\hypersetup{
  pdftitle={Syndrome-Verified Neural Pre-Decoding for Quantum Error Correction},
  pdfauthor={Tianyi Bao, Mabiao Long, Zichao He, Yehui Tang, Junchi Yan},
  pdfkeywords={Quantum Error Correction, Graph Neural Networks}
}

\newcommand{\ours}{CoD}

\title{Syndrome-Verified Neural Pre-Decoding\\for Quantum Error Correction}
\renewcommand{\shorttitle}{\textsc{Syndrome-Verified Neural Pre-Decoding for QEC}}
\renewcommand{\headeright}{Preprint}
\renewcommand{\undertitle}{Preprint}
\date{}
\author{Tianyi Bao\textsuperscript{1}\quad
  Mabiao Long\textsuperscript{1,2}\quad
  Zichao He\textsuperscript{1}\quad
  Yehui Tang\textsuperscript{3}\quad
  Junchi Yan\textsuperscript{1,2,}\thanks{Corresponding author.}\\[5pt]
  \normalfont\textsuperscript{1}Shanghai Jiao Tong University\qquad
  \normalfont\textsuperscript{2}Shanghai Innovation Institute\qquad
  \normalfont\textsuperscript{3}Renmin University of China}

\begin{document}

\maketitle
\begingroup
\renewcommand{\thefootnote}{}
\footnotetext[0]{\href{mailto:btyll05@sjtu.edu.cn}{\texttt{btyll05@sjtu.edu.cn}}\qquad
  \href{mailto:yanjunchi@sjtu.edu.cn}{\texttt{yanjunchi@sjtu.edu.cn}}}
\endgroup

\begin{abstract}
Practical fault-tolerant quantum computing requires decoders that combine high logical accuracy with low per-shot overhead under realistic circuit-level noise. However, classical algorithmic decoders repeatedly run costly iterative inference or algebraic search even on recurring local fault patterns, whereas standalone neural decoders rely on large models and massive training budgets while producing logical predictions that cannot be verified against the observed syndrome. Here we present a syndrome-verified, backend-agnostic neural pre-decoding framework operating directly on the circuit-level detector error model (DEM). Using a compact message-passing network ($\sim 1.7\times 10^{5}$ parameters) restricted to $K$-hop active subgraphs around fired detectors, the pre-decoder estimates mechanism-level fault posteriors at a computational cost that scales with active syndrome volume rather than full decoding-graph size. Through a commit-or-defer routing rule (CoD), thresholded candidates are committed without invoking the backend—either directly or after lightweight posterior-guided local repair—only when they yield zero syndrome residual on the full DEM, while unresolved rare shots are deferred to a classical decoder guided by the same soft posteriors. Across 20 circuit-level benchmark configurations spanning bivariate bicycle (BB), random quantum Tanner, rotated surface, and triangular colour codes paired with BP-OSD, Relay-BP, and MWPM, CoD lowers the mean logical error rate (LER) in all 20 settings at $p=0.002$—by up to $48.5\%$—while removing $90.4\%$--$99.8\%$ of backend calls. In our circuit-level comparisons with transformer decoders, CoD achieves lower observed LER with substantially fewer training samples. Trained on roughly $3\times 10^{6}$ shots per model, it outperforms full-graph neural message passing on BB72 and BB144 under code-capacity noise with $42$--$56\times$ fewer neural inference FLOPs.
\end{abstract}

\section{Introduction}
\label{sec:introduction}

Noise limits the reliability of quantum computation \citep{preskill2018quantum}, and quantum error correction (QEC) provides the foundation for protecting logical information \citep{shor1995scheme, terhal2015quantum} as processors scale \citep{google2023suppressing, bluvstein2024logical, google2025below}. Surface codes benefit from mature, efficient decoders, but strong logical error suppression comes at a substantial cost in physical qubits, because each logical qubit occupies its own block whose size grows quadratically with the code distance \citep{fowler2012surface, higgott2025sparse}. Higher-rate quantum low-density parity-check (qLDPC) families, exemplified by bivariate bicycle (BB) codes, encode many logical qubits in one block and offer a route to substantially lower overhead \citep{breuckmann2021quantum, bravyi2024high}. This advantage, however, has to be paid for in decoding. The efficiency of surface-code matching decoders rests on a graphlike representation in which each error component flips at most two detectors, so inference reduces to matching on a graph \citep{dennis2002topological, higgott2025sparse}. In qLDPC codes, a single fault can flip more than two detectors, giving rise to a hyperedge in the decoding model. Short cycles and stabilizer-induced symmetries further complicate inference, and the same syndrome can be consistent with different logical outcomes \citep{poulin2008iterative, roffe2020decoding, kuo2022degeneracy}. Under circuit-level noise, a single fault can also produce detection events across syndrome-extraction rounds \citep{bravyi2024high}. Decoding qLDPC codes is therefore a genuinely non-local inference problem, and the decoders that make these codes practical have to balance the accuracy of that inference against its cost on every shot \citep{bravyi2024high, muller2025relay}.

Most existing decoders strike this balance in one of two ways. On the one hand, algorithmic decoders start from fast, single-stage inference. On surface codes, a graphlike error model makes minimum-weight perfect matching (MWPM) applicable, and sparse blossom can resolve well-separated clusters of detection events locally~\citep{dennis2002topological, higgott2025sparse}. On qLDPC codes the fast option is belief propagation (BP), but BP often fails to reproduce the syndrome even for sparse, local faults, as its marginals split between degenerate configurations \citep{poulin2008iterative, kuo2022degeneracy}.
In BP with ordered statistics decoding (OSD), abbreviated BP-OSD, the second stage is called when the BP output fails the syndrome check: OSD solves for a consistent correction by Gaussian elimination, a step cubic in the code size~\citep{panteleev2021degenerate, roffe2020decoding}. Relay-BP re-runs BP with disordered memory strengths in successive legs over the whole decoding graph and can continue after finding a syndrome-consistent solution~\citep{muller2025relay}.
These additional steps improve accuracy at a computational cost, but neither method learns to predict faults from recurring local syndrome patterns, so both repeat the inference when the same pattern appears on another shot.
On the other hand, standalone neural decoders learn the decoding map from simulated shots and can match or exceed algorithmic decoders in accuracy, either by mapping the syndrome straight to the logical outcome \citep{bausch2024learning, hu2025graphqec, blue2026machine}, or by learning the message passing itself \citep{liu2019neural, maan2025astra}.
This accuracy is expensive, especially under circuit-level noise: training budgets for recurrent transformers can stand at $10^{9}$ shots~\citep{bausch2024learning, blue2026machine}, and the models reach tens of millions of parameters~\citep{blue2026machine}. Even under code-capacity noise, learned message passing can run many rounds over the entire decoding graph~\citep{maan2025astra}.
For standalone models that directly predict a logical label, the output is taken on trust, since the label cannot be checked against the syndrome, and the classical decoder is discarded altogether.

Recent work has therefore begun to connect the two by placing a learned model in front of a classical decoder, and the designs differ in what the model hands over.
In the first kind, the network applies hard local corrections and the classical decoder decodes the residual syndrome~\citep{meinerz2022scalable}; this is cheap, but the corrections are applied without a check, and the decoder receives no soft information.
In the second, the network predicts edge weights for a matching decoder~\citep{peled2026neuralmatching}. These weights are specific to the matching graph, and MWPM must still run on every shot to produce a correction.
In the third, a learned message-passing decoder takes the place of BP, and OSD is called only when it fails to converge~\citep{maan2025astra}; this skips OSD on the shots the network settles, but every shot pays for gated recurrent unit (GRU) message passing over the entire decoding graph, so the cost grows rapidly.
Given these limitations, we argue that a neural pre-decoder should be (i) \emph{cheap}: its per-shot cost scales with the fired detectors rather than with the size of the decoding graph; (ii) \emph{syndrome-verified}: any shot it settles on its own passes an explicit full-DEM syndrome check, guaranteeing that a committed logical failure requires mispredicting at least a full DEM logical distance of fault mechanisms; and (iii) \emph{guiding}: the shots it cannot settle still receive what it has learned, in a form the backend can use; and (iv) \emph{backend-agnostic}: its output is not tied to a particular decoder. A logical label alone cannot be checked against the syndrome. A hard correction can be checked and used to update the residual syndrome, but it carries no per-fault confidence, while matching weights are tied to the matching graph. Mechanism-level fault posteriors on the detector error model (DEM) can be thresholded to produce a checkable candidate, and the same soft estimates can guide any DEM-based backend.

Accordingly, we propose a syndrome-verified neural pre-decoding framework—denoted \ours{} for its commit-or-defer routing—that couples a compact fault-posterior network with a zero-residual commit rule, local repair, and a posterior handoff unified across codes and backends.
\ours{} is designed to meet all four requirements above.
Relative to algorithmic decoding, it bypasses the backend on most shots and informs it on the rest. Relative to standalone neural decoding, CoD verifies each candidate before commitment and keeps the network compact by deferring unresolved shots to the classical backend.
Relative to earlier two-stage designs, its candidate is accepted only after a syndrome check, its posteriors can be handed to any DEM-based backend, its neural cost scales with the fired detectors, and a failed check triggers a local repair before the backend is called.
\ours{} thus treats learning and classical decoding as complementary: the network handles the patterns that recur across shots, and the classical decoder searches the rare cases that remain.
To our knowledge, \ours{} is the first learned pre-decoder that operates on the circuit-level DEM of general qLDPC codes and can precede any DEM-based decoder. In summary, our contributions are as follows.

1) \textbf{A syndrome-verified, backend-agnostic pre-decoding framework.} \ours{} places a learned fault-posterior model in front of a classical decoder. A candidate that passes a syndrome check on the full DEM is committed without calling the backend. A candidate that fails is not deferred at once: a posterior-guided local repair first searches for a syndrome-consistent correction, and only the remaining shots are deferred, together with the same posteriors. Because these posteriors are defined on DEM mechanisms, they can guide any DEM-based backend. Because every committed output—direct or locally repaired—corresponds to a syndrome-consistent fault configuration on the full DEM, any committed logical failure requires at least $d_{\mathrm{log}}$ mispredicted mechanisms.

2) \textbf{An efficient network on active subgraphs.} The predictor runs GRU message passing only on $K$-hop active subgraphs around the fired detectors, so its neural message-passing cost scales with the active-subgraph size rather than with the decoding graph. It aggregates messages by both sum and maximum and reads out each fault probability as a correction to its prior log-odds. The same architecture, with about $1.7\times10^{5}$ parameters, is used across the code families.

3) \textbf{Data-efficient decoding at low neural cost.} With about $3\times10^{6}$ training shots per model, \ours{} lowers the mean logical error rate (LER) in all 20 code--backend configurations at $p=0.002$, spanning four code families with BP-OSD, MWPM and Relay-BP, by up to 48.5\%, and removes 90.4--99.8\% of backend calls. It achieves lower mean LER than a standard graph neural decoder with 42--56$\times$ fewer floating-point operations (FLOPs) per neural inference, and uses 19--123$\times$ fewer training shots than transformer decoders under circuit-level noise.

\section{Preliminaries}
\label{sec:preliminaries}

\subsection{QEC and DEMs}
\label{sec:prelim-qec}

\textbf{Stabilizer codes.}
QEC protects $k$ logical qubits by encoding them into $n$ physical qubits. A stabilizer code specifies the valid encoded states through commuting Pauli operators, called stabilizers \citep{gottesman1996class,calderbank1998quantum}. Formally, let $\mathcal S$ be an Abelian subgroup of the $n$-qubit Pauli group, with $-I\notin\mathcal S$ and $n-k$ independent generators, where $I$ is the identity operator. An encoded state $|\vpsi\rangle$ is fixed by every stabilizer $S\in\mathcal S$: $S|\vpsi\rangle=|\vpsi\rangle,\forall S\in\mathcal S.$
These states form a $2^k$-dimensional code space. If a Pauli error $E$ anticommutes with $S$, then
$S(E|\vpsi\rangle)=-E|\vpsi\rangle.$ Measuring $S$ therefore changes its outcome from $+1$ to $-1$, revealing evidence of the error. The code is denoted $[[n,k,d]]$, where $d$ is the minimum weight of a Pauli operator that commutes with every stabilizer but is not a stabilizer up to global phase. The codes considered here are Calderbank--Shor--Steane (CSS) codes, whose generators separate into $X$-type and $Z$-type checks \citep{calderbank1996good,steane1996multiple}.

\textbf{Memory experiments.}
A memory experiment tests recovery of encoded logical information after repeated noisy syndrome extraction \citep{google2023suppressing}. A $Z$-memory experiment prepares $k$ logical qubits in $|0\rangle_L^{\otimes k}$, performs $T$ stabilizer-measurement rounds, then measures the data qubits in the $Z$ basis; their parities give the $k$ logical $Z$ outcomes. An $X$-memory experiment instead prepares $|+\rangle_L^{\otimes k}$ and uses $X$-basis readout. Preparation, gate and measurement errors can alter the record. A \emph{detector} checks a recorded parity that is deterministic without noise and fires when it differs from its reference \citep{gidney2021stim}; the parity of consecutive measurements of the same stabilizer, for example, detects changes between rounds. The $D$ outcomes form the \emph{detector syndrome} $\vs\in\sF_2^D$, hereafter the syndrome, over the binary field $\sF_2$, with $s_i=1$ when detector $i\in\{1,\ldots,D\}$ fires. Let $\vy^{\mathrm{logical}}\in\sF_2^k$ record logical readout flips relative to the prepared values. From $\vs$, the decoder predicts $\hat{\vy}^{\mathrm{logical}}\in\sF_2^k$; correcting the readout recovers the stored logical values exactly when $\hat{\vy}^{\mathrm{logical}}=\vy^{\mathrm{logical}}.$

\textbf{DEMs.}
A DEM describes how circuit errors produce syndrome bits and logical readout flips by assigning each mechanism an occurrence probability and the detectors and logical observables it flips. These effects follow from propagating errors through the measurement circuit \citep{gidney2021stim}.

For the independent-mechanism DEM used here, let $\vy^{\mathrm{fault}}\in\sF_2^m$ indicate which of the $m$ mechanisms occur, indexed by $j=1,\ldots,m$. The vector $\vpi=(\pi_j)_{j=1}^m\in(0,1)^m$ contains their prior occurrence probabilities before the syndrome is observed, as specified by the circuit noise model and its physical error-rate parameter $p$. The fault indicators are sampled independently: $y_j^{\mathrm{fault}}\overset{\mathrm{ind}}{\sim}\operatorname{Bernoulli}(\pi_j).$
Define $\mH\in\sF_2^{D\times m}$ and $\mL\in\sF_2^{k\times m}$, where $H_{ij}=1$ if mechanism $j$ flips detector $i$, and $L_{aj}=1$ if it flips logical observable $a\in\{1,\ldots,k\}$. The resulting syndrome and logical labels are
\begin{equation}
\label{eq:dem}
\vs=\mH\vy^{\mathrm{fault}},\qquad \vy^{\mathrm{logical}}=\mL\vy^{\mathrm{fault}}.
\end{equation}
The products are over $\sF_2$, so repeated flips cancel in pairs. Together, $\mH,\mL,\vpi$ specify the model.

\subsection{Decoding}
\label{sec:prelim-decoding}

With $\mH,\mL$ fixed, a decoder $f:\sF_2^D\times(0,1)^m\to\sF_2^k$ predicts logical flips from the syndrome and priors. It can predict them directly or first estimate a fault candidate $\hat{\vy}^{\mathrm{fault}}\in\sF_2^m$ and return
\begin{equation}
\label{eq:fault-prediction}
f(\vs,\vpi)=\mL\hat{\vy}^{\mathrm{fault}}.
\end{equation}
Probabilistic fault prediction estimates posterior marginals $q_j\approx p_j(\vs)=\Pr[y_j^{\mathrm{fault}}=1\mid\vs]$, collected in $\vq\in[0,1]^m$, and thresholds them as $\label{eq:fault-threshold}\hat y_j^{\mathrm{fault}}=\mathbf1[q_j\ge\tfrac12]$, where $\mathbf1[\cdot]$ is the indicator. The candidate is syndrome-consistent when $\mH\hat{\vy}^{\mathrm{fault}}=\vs$; the soft probabilities can also guide an algorithmic backend. Both strategies admit algorithmic or learned decoders (Section~\ref{sec:related}); $\vpi$ is fixed across shots under the same noise model.

\section{Syndrome-Verified Neural Pre-Decoding}
\label{sec:method}

\begin{figure}[t]
\centering
\input{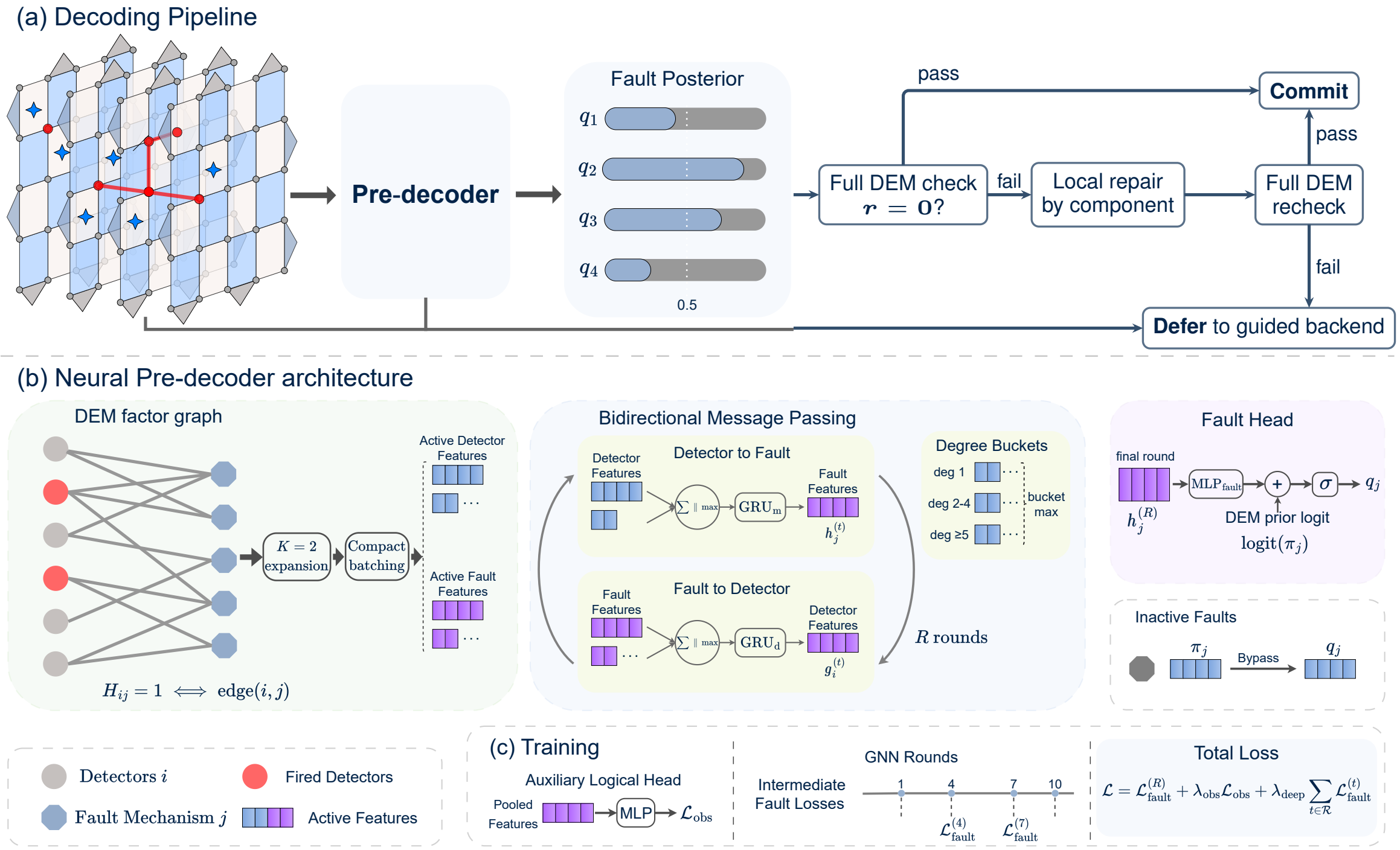}
\caption{Overview of \ours{}. A network estimates fault posteriors on the active DEM subgraph. Syndrome-consistent candidates are committed, either directly or after local repair; other shots are passed to a classical decoding procedure guided by the posterior. After a failed syndrome check, \ours{} searches the most uncertain faults in each residual component.}
\label{fig:overview}

\end{figure}

\ours{} is a data-efficient neural pre-decoder that estimates fault probabilities $q_j\approx p_j(\vs)$ with a lightweight network on a compact active subgraph (Section~\ref{sec:model}). These estimates support two decisions, shown in Fig.~\ref{fig:overview}: \emph{commit} a syndrome-consistent candidate without invoking the backend (Section~\ref{sec:commit}), or \emph{defer} and use the soft probabilities to guide the backend (Section~\ref{sec:defer}). The commit policy includes direct acceptance and local repair with logical class selection (Algorithm~\ref{alg:repair}). Section~\ref{sec:training} describes how the model is trained for this strategy.

\subsection{Pre-Decoder Architecture}
\label{sec:model}

Given syndrome $\vs$ and DEM $(\mH,\mL,\vpi)$, the neural pre-decoder constructs an active bipartite graph, encodes detector and mechanism features, and passes recurrent messages between the two node types. A shared head maps final mechanism states to fault probabilities.

\textbf{Input Graph.}
The DEM defines a bipartite graph with one node per detector and one node per fault mechanism. An edge connects detector node $i$ and mechanism node $j$ whenever $H_{ij}=1$, giving the neighbourhoods
$\label{eq:neighbours}
N_{\mathrm D}(j)=\{i:H_{ij}=1\},
N_{\mathrm M}(i)=\{j:H_{ij}=1\}.$ Each mechanism node connects to every detector affected by the corresponding fault.

\textit{Detector node features.}
For each detector node $i$, let $\tau_i$ be its recorded time layer divided by $T$, and let $c_i$ be the supplied check-type indicator: $1$ for a recorded $X$-check and $0$ for a recorded $Z$-check or an unannotated detector. Its four-dimensional input vector is
\begin{equation}
\label{eq:detector-features}
\vx_i^{\mathrm d}=
\big[s_i,\ \tau_i,\ c_i,\ \log(1+|N_{\mathrm M}(i)|)\big]^\top\in\mathbb R^4.
\end{equation}
These features combine the observed syndrome bit with the detector's time layer, check-type metadata, and connectivity in the full DEM graph.

\textit{Mechanism node features.}
Let $\alpha_{\pi}>0$ be a fixed prior-feature scaling coefficient. The logit transform gives the prior log-odds $\operatorname{logit}\pi_j=\log[\pi_j/(1-\pi_j)]$. Using the $k$ entries of column $j$ of $\mL$, each mechanism node $j$ carries
\begin{equation}
\label{eq:mechanism-features}
\vx_j^{\mathrm m}=
\big[\alpha_{\pi}\operatorname{logit}\pi_j,\ \log(1+|N_{\mathrm D}(j)|),\ L_{1j},\ldots,L_{kj}\big]^\top
\in\mathbb R^{k+2}.
\end{equation}
The scaled log-odds encode prior occurrence probability, the degree counts affected detectors, and the final $k$ bits identify flipped logical observables. Both feature vectors represent binary entries as real-valued zeros and ones. Detector features thus encode observed evidence, and mechanism features describe possible fault explanations.

\textbf{Encoders.}
Let $d_{\mathrm h}$ be the common hidden width and $R$ the number of message-passing rounds. We write $\vh_j^{(t)},\vg_i^{(t)}\in\mathbb R^{d_{\mathrm h}}$ for mechanism and detector states after round $t=0,\ldots,R$, with $t=0$ denoting the encoder outputs. The affine encoders have learned weights $\mE_{\mathrm m}\in\mathbb R^{d_{\mathrm h}\times(k+2)}$, $\mE_{\mathrm d}\in\mathbb R^{d_{\mathrm h}\times4}$ and biases $\ve_{\mathrm m},\ve_{\mathrm d}\in\mathbb R^{d_{\mathrm h}}$, and initialize the states as
\begin{equation}
\label{eq:node-encoders}
\vh_j^{(0)}=\mE_{\mathrm m}\vx_j^{\mathrm m}+\ve_{\mathrm m},\qquad
\vg_i^{(0)}=\mE_{\mathrm d}\vx_i^{\mathrm d}+\ve_{\mathrm d}.
\end{equation}

\textbf{Message passing on the active subgraph.}
Full-graph neural decoding propagates syndrome information through repeated message passing \citep{maan2025astra}, with FLOP cost growing with graph size and the number of rounds. At low physical error rates, faults typically form small, separated clusters \citep{hillmann2025localized}, motivating computation near fired detectors.

\textit{Active subgraph.}
Starting from the fired-detector set $\mathcal D_0(\vs)=\{i:s_i=1\}$, we expand the subgraph for $K$ steps. Each detector--mechanism--detector expansion counts as one hop (two bipartite edges), giving
\begin{equation}
\label{eq:active-subgraph}
\begin{aligned}
\mathcal M_h(\vs)&=N_{\mathrm M}(\mathcal D_{h-1}(\vs)),\\
\mathcal D_h(\vs)&=\mathcal D_{h-1}(\vs)\cup N_{\mathrm D}(\mathcal M_h(\vs)),\qquad h=1,\ldots,K,
\end{aligned}
\end{equation}
where neighbourhoods of sets are unions of node neighbourhoods. The active subgraph contains $\mathcal M_K(\vs)$, all adjacent detectors, and the DEM edges between them. Their observed syndrome bits retain odd-parity evidence from fired detectors and even-parity evidence from non-fired detectors. We encode the nodes and perform $R$ message-passing rounds on this fixed subgraph.

\textit{Sum--max message aggregation.}
Detector syndromes constrain the joint parity of neighbouring faults. To capture both cumulative evidence and the strongest response in each feature, $\operatorname{agg}$ concatenates the sum and coordinatewise maximum of neighbouring states before each node update. For a mechanism node at round $t\ge1$,
\begin{equation}
\label{eq:aggregation}
\operatorname{agg}_{i\in N_{\mathrm D}(j)}\vg_i^{(t-1)}=
\left[\,\sum_{i\in N_{\mathrm D}(j)}\vg_i^{(t-1)}\ \middle\|\ \max_{i\in N_{\mathrm D}(j)}\vg_i^{(t-1)}\,\right]
\in\mathbb R^{2d_{\mathrm h}}.
\end{equation}
The same operator aggregates mechanism states at detectors. Learned projections combine the summaries before each update. Maxima are computed in degree buckets by batched reduction over padded neighbour states, with padding masked out.

\textit{GRU state updates.}
GRUs let each node retain previous information or revise it using new messages \citep{cho2014learning}. At each round $t=1,\ldots,R$, $\mathrm{GRU}_{\mathrm m}$ first updates mechanism states from detector states, then $\mathrm{GRU}_{\mathrm d}$ updates detector states from the new mechanism states. Each update combines projected messages, original features and a bias with the previous state:
\begin{equation}
\label{eq:round}
\begin{aligned}
\vh_j^{(t)}&=\mathrm{GRU}_{\mathrm m}\!\Big(\mW_{\mathrm m}\operatorname*{agg}_{i\in N_{\mathrm D}(j)}\vg_i^{(t-1)}+\mU_{\mathrm m}\vx_j^{\mathrm m}+\vb_{\mathrm m},\;\vh_j^{(t-1)}\Big),\\
\vg_i^{(t)}&=\mathrm{GRU}_{\mathrm d}\!\Big(\mW_{\mathrm d}\operatorname*{agg}_{j\in N_{\mathrm M}(i)\cap\mathcal M_K(\vs)}\vh_j^{(t)}+\mU_{\mathrm d}\vx_i^{\mathrm d}+\vb_{\mathrm d},\;\vg_i^{(t-1)}\Big).
\end{aligned}
\end{equation}
The learned message projections are $\mW_{\mathrm m},\mW_{\mathrm d}\in\mathbb R^{d_{\mathrm h}\times2d_{\mathrm h}}$, feature projections are $\mU_{\mathrm m}\in\mathbb R^{d_{\mathrm h}\times(k+2)}$ and $\mU_{\mathrm d}\in\mathbb R^{d_{\mathrm h}\times4}$, and biases are $\vb_{\mathrm m},\vb_{\mathrm d}\in\mathbb R^{d_{\mathrm h}}$. To keep the model compact, all update parameters are shared across rounds.

\textbf{Fault-probability readout.}
Let $\mathrm{MLP}_{\mathrm{fault}}$ be a shared two-layer multilayer perceptron (MLP) with a scalar output and a sigmoid-weighted linear unit (SiLU) activation between its layers, and let $\sigma$ denote the sigmoid. We compute posterior probability estimates from the final states:
\begin{equation}
\label{eq:residual}
q_j=
\begin{cases}
\sigma\!\left(\operatorname{logit}\pi_j+\mathrm{MLP}_{\mathrm{fault}}(\vh_j^{(R)})\right),
& j\in\mathcal M_K(\vs),\\
\pi_j, & j\notin\mathcal M_K(\vs).
\end{cases}
\end{equation}
The head learns a syndrome-dependent correction to the prior log-odds; the sigmoid maps their sum to a posterior probability estimate. Inactive mechanisms retain their physical priors. The complete vector $\vq$ supplies the commitment and handoff rules below.

\subsection{Zero-Residual Commit and Local Repair}
\label{sec:commit}

\textbf{Direct commit.} We threshold the posteriors as in Section~\ref{sec:prelim-decoding} to obtain the candidate $\hat{\vy}^{\mathrm{fault}}=\mathbf1[\vq\ge\tfrac12]$. Since thresholding need not satisfy the detector parity constraints, we compute the \emph{syndrome residual} on the full DEM,
\begin{equation}
\label{eq:check}
\vr=\vs\oplus \mH\hat{\vy}^{\mathrm{fault}}\in\sF_2^D,
\end{equation}
where $\oplus$ denotes componentwise addition modulo two. The set of syndrome-consistent fault configurations is $\mathcal E_{\vs}=\{\vx\in\sF_2^m:\mH\vx=\vs\}$. If $\vr=\vzero$, equivalently $\hat{\vy}^{\mathrm{fault}}\in\mathcal E_{\vs}$, we immediately \emph{commit} and return $\hat{\vy}^{\mathrm{logical}}=\mL\hat{\vy}^{\mathrm{fault}}$ without invoking the backend.

\textbf{Local repair with logical class selection.} When the thresholded candidate fails the syndrome check, \ours{} uses the residual $\vr$ of Eq.~(\ref{eq:check}) and the neural posteriors to search for a syndrome-consistent explanation before invoking the backend. Let $\vq=\vq^{(R)}$ denote the final-round posteriors and $\mathcal R\subseteq\{1,\ldots,R-1\}$ the intermediate message-passing rounds equipped with deep-supervision readouts (Section~\ref{sec:training}). Their predictions form $\mathcal Q=\{\vq^{(t)}:t\in\mathcal R\}$. The fixed configuration $\theta$ specifies the search budgets and acceptance conditions. Algorithm~\ref{alg:repair} gives the resulting decision rule.

\textbf{Candidate generation.}
The residual and its neighbourhood in the DEM graph identify mechanisms eligible for repair. Initial small-flip and residual-component searches prioritise mechanisms with small $|q_j-\tfrac12|$. If these searches fail, the procedure considers thresholded intermediate predictions and then bounded extended searches. A successful search returns a candidate $\vu\in\mathcal E_{\vs}$, verified by $\mH\vu=\vs$ on the full DEM, together with a provisional logical prediction obtained by comparing syndrome-preserving alternatives. Failure returns $(\bot,\bot)$.

\textbf{Logical class selection within local repair.}
For accepted candidates from the initial local searches, we compare nearby syndrome-consistent explanations by logical class. Given a local mechanism pool $\mathcal P$, bounded proposals and variations in $\ker\mH\cap\ker\mL$ generate finite sets
\begin{equation}
  \mathcal Z_{\vc}(\vu)\subseteq
  \{\vz\in\sF_2^m:\operatorname{supp}(\vz)\subseteq\mathcal P,\;
    \mH\vz=\vzero,\;\mL\vz=\vc\}.
  \label{eq:repair-alternatives}
\end{equation}
The zero alternative belongs to $\mathcal Z_{\vzero}(\vu)$, and each distinct configuration is counted once. For the represented classes $\mathcal K_{\mathrm{loc}}=\{\vc:\mathcal Z_{\vc}(\vu)\ne\varnothing\}$, we define the independent-mechanism DEM probability, the class mass and the selected class by
\begin{equation}
  \begin{aligned}
    P_{\vpi}(\vu)&=\prod_{j=1}^m\pi_j^{u_j}(1-\pi_j)^{1-u_j},\\
    M_{\vc}(\vu)&=\sum_{\vz\in\mathcal Z_{\vc}(\vu)}P_{\vpi}(\vu\oplus\vz),
    \qquad \vc^{\star}\in\arg\max_{\vc\in\mathcal K_{\mathrm{loc}}}M_{\vc}(\vu).
  \end{aligned}
  \label{eq:class-mass}
\end{equation}
The selected output is $\hat{\vy}^{\mathrm{logical}}=\mL\vu\oplus\vc^{\star}$, with deterministic tie-breaking. We approximate logical-class decoding by comparing class masses over the finite candidate set. Candidates obtained from intermediate predictions or extended searches use their provisional logical output; an empty local pool also leaves that output unchanged.

\textbf{Acceptance and deferral.}
For repaired candidates, $A_{\theta}(\vu,\hat{\vy}^{\mathrm{logical}})$ tests the fixed consistency and search-budget criteria specified by $\theta$. Acceptance is determined before logical class selection and is unaffected by its outcome. Let $\mathcal C$ denote the event that a shot is committed, either directly or after an accepted local repair. Its complement $\mathcal C^c$ consists of shots deferred to the guided backend of Section~\ref{sec:defer}, which returns $\hat{\vy}_{\mathrm G}^{\mathrm{logical}}(\vs)$ using the original syndrome and final-round posteriors.

\begin{algorithm}[htbp]
\caption{\ours{} inference for one shot using local repair with logical class selection}
\label{alg:repair}
\small
\begin{algorithmic}[1]
\Require DEM $(\mH,\mL,\vpi)$; syndrome $\vs$; posteriors $\vq,\mathcal Q$; configuration $\theta$
\Ensure Logical prediction $\hat{\vy}^{\mathrm{logical}}$
\State $\hat{\vy}^{\mathrm{fault}}\gets\mathbf1[\vq\ge\tfrac12]$;\quad $\vr\gets\vs\oplus\mH\hat{\vy}^{\mathrm{fault}}$
\If{$\vr=\vzero$}
  \State \Return $\mL\hat{\vy}^{\mathrm{fault}}$ \Comment{direct commit}
\EndIf
\State $(\vu,\hat{\vy}^{\mathrm{logical}})\gets\Call{Repair}{\hat{\vy}^{\mathrm{fault}},\vr,\vq,\mathcal Q;\theta}$
\If{$\vu\in\mathcal E_{\vs}$ and $A_{\theta}(\vu,\hat{\vy}^{\mathrm{logical}})$}
  \If{$\vu$ was obtained by an initial local search}
    \State Construct $\mathcal P$ and $\{\mathcal Z_{\vc}(\vu)\}$ under the budget in $\theta$
    \If{$\mathcal P\ne\varnothing$}
      \State Select $\vc^{\star}\in\arg\max_{\vc\in\mathcal K_{\mathrm{loc}}}M_{\vc}(\vu)$ with the configured tie rule
      \State $\hat{\vy}^{\mathrm{logical}}\gets\mL\vu\oplus\vc^{\star}$
    \EndIf
  \EndIf
  \State \Return $\hat{\vy}^{\mathrm{logical}}$ \Comment{commit after repair}
\EndIf
\State \Return $\hat{\vy}_{\mathrm G}^{\mathrm{logical}}(\vs)$ \Comment{guided backend on the original syndrome}
\end{algorithmic}
\end{algorithm}

\textbf{DEM logical distance.} We define the logical distance of the full DEM as
\begin{equation}
\label{eq:dem-distance}
d_{\mathrm{log}}=\min\{|\vz|:\vz\in\sF_2^m,\ \mH\vz=\vzero,\ \mL\vz\ne\vzero\},
\end{equation}
where $|\vz|$ denotes Hamming weight~\citep{macwilliams1977theory}. The distance $d_{\mathrm{log}}$ counts mechanisms, whereas the code distance $d$ counts physical-qubit support. We set $d_{\mathrm{log}}=+\infty$ if the set is empty.

Every committed decision on $\mathcal C$—whether accepted directly ($\vv=\hat{\vy}^{\mathrm{fault}}$) or after local repair and class selection ($\vv=\vu\oplus\vz^\star$ for $\vz^\star\in\mathcal Z_{\vc^\star}(\vu)$)—is backed by an explicit syndrome-consistent fault representative $\vv\in\mathcal E_{\vs}$ satisfying $\mH\vv=\vs$ and $\mL\vv=\hat{\vy}^{\mathrm{logical}}$. Consequently, its discrepancy $\vz=\vy^{\mathrm{fault}}\oplus\vv$ against the true fault realization satisfies $\mH\vz=\vzero$. Unlike standalone neural decoders whose direct logical predictions cannot be verified against $\vs$, a committed output can suffer a logical failure ($\mL\vz\ne\vzero$) only if $\vz$ forms a non-trivial undetectable logical fault. This requires $|\vz|\ge d_{\mathrm{log}}$ mispredicted DEM mechanisms and is impossible when $d_{\mathrm{log}}=+\infty$.

\subsection{Backend Handoff}
\label{sec:defer}

On deferred shots, $\mathcal C^c$, \ours{} invokes a classical backend on the original syndrome $\vs$ and returns $\hat{\vy}^{\mathrm{logical}}=\hat{\vy}_{\mathrm G}^{\mathrm{logical}}(\vs)$. The posteriors $\vq$ guide the backend through prior blending or conditioned search, depending on the backend.

\textbf{Prior blending.} For BP-OSD and MWPM, we form modified backend-input probabilities $\vpi'$ with a guidance coefficient $\beta\in[0,1]$:
\begin{equation}
\label{eq:handoff}
\operatorname{logit}\pi'_j=(1-\beta)\operatorname{logit}\pi_j+\beta\operatorname{logit}q_j.
\end{equation}
Setting $\beta=0$ retains the physical priors, $\beta=1$ uses the neural estimates, and intermediate values apply a partial correction. The backend decodes the original syndrome using these modified probabilities.

\textbf{Conditioned search.} Alternatively, the guided backend first obtains an initial fault candidate $\hat{\vy}^{\mathrm{fault,base}}$ using $\vpi$. Among mechanisms for which $\mathbf1[q_j>1/2]\ne\hat y_j^{\mathrm{fault,base}}$, we select $j_\star$ with the largest absolute change in log-odds from the physical prior, provided that this change exceeds a numerical tolerance. The strict inequality resolves ties to zero within this search. We write $j_\star=\varnothing$ when none is eligible. Otherwise, fixing the selected mechanism to $b=\mathbf1[q_{j_\star}>1/2]$ restricts the search to $\{\vu\in\mathcal E_{\vs}:u_{j_\star}=b\}$. The additional backend run targets the equivalent reduced constraint
\begin{equation}
\label{eq:conditioned-syndrome}
\mH_{-j_\star}\vu_{-j_\star}=\vs\oplus \mH_{:j_\star}b
\end{equation}
using the original priors $\vpi_{-j_\star}$. Here $\mH_{:j_\star}$ is column $j_\star$, and the subscript $-j_\star$ removes the selected column or component. Restoring the fixed bit gives a candidate $\hat{\vy}^{\mathrm{fault,cond}}$.

To compare the candidates, we use the independent-mechanism DEM probability $P_{\vpi}(\cdot)$ defined in Section~\ref{sec:commit}. The guided logical prediction is
\begin{equation}
\label{eq:guided-return}
\hat{\vy}_{\mathrm G}^{\mathrm{logical}}(\vs)=
\begin{cases}
\mL\hat{\vy}^{\mathrm{fault,cond}}, &
\begin{aligned}
&\text{if }j_\star\ne\varnothing,\quad \hat{\vy}^{\mathrm{fault,cond}}\in\mathcal E_{\vs},\\
&\text{and }\bigl[\hat{\vy}^{\mathrm{fault,base}}\notin\mathcal E_{\vs}\lor P_{\vpi}(\hat{\vy}^{\mathrm{fault,cond}})>P_{\vpi}(\hat{\vy}^{\mathrm{fault,base}})\bigr],
\end{aligned}\\[6pt]
\mL\hat{\vy}^{\mathrm{fault,base}}, & \text{otherwise}.
\end{cases}
\end{equation}

\subsection{Training Objective}
\label{sec:training}

Overall, with coefficients $\lambda_{\mathrm{obs}}$ for the auxiliary logical loss and $\lambda_{\mathrm{deep}}$ for the intermediate fault losses, the total objective $\mathcal L$ is
\begin{equation}
\label{eq:loss}
\mathcal L=\mathcal L_{\mathrm{fault}}^{(R)}+\lambda_{\mathrm{obs}}\,\mathcal L_{\mathrm{obs}}+\lambda_{\mathrm{deep}}\sum_{t\in\mathcal R}\mathcal L_{\mathrm{fault}}^{(t)},
\end{equation}
where $\mathcal L_{\mathrm{fault}}^{(t)}$ is the corrected reweighted binary cross-entropy for fault labels at round $t$, $\mathcal L_{\mathrm{obs}}$ is the auxiliary logical-label cross-entropy, and $\mathcal R\subseteq\{1,\ldots,R-1\}$ contains the rounds used for deep supervision. The objective combines direct logical supervision with learning fault posteriors for commitment and backend guidance.

\textbf{Reweighted fault loss.}
The final-round loss $\mathcal L_{\mathrm{fault}}^{(R)}$ supervises individual fault labels $\vy^{\mathrm{fault}}$. Fired mechanisms are sparse, so we use a fixed positive-class weight $w$ in binary cross-entropy to increase their contribution. The weight is the ratio of the expected number of non-fired to fired mechanisms under the training priors, clipped at a maximum. Because commitment and backend guidance use $q_j$ as an estimate of $p_j(\vs)$, we correct the logit shift introduced by weighting. For $0<p_j(\vs)<1$, minimising expected weighted binary cross-entropy yields $\operatorname{logit}p_j(\vs)+\log w$ as the training logit. We therefore store $\log w$ as a constant offset and train using logits $\operatorname{logit}q_j+\log w$, while decoding uses $q_j$. This preserves the posterior target at the population optimum, with endpoint probabilities understood as limits.

\textbf{Auxiliary logical loss.}
An auxiliary head pools the final mechanism states, weighted by $\vq$, into each observable and predicts $\vy^{\mathrm{logical}}$. Its cross-entropy $\mathcal L_{\mathrm{obs}}$ provides a direct logical training signal alongside the individual fault labels. The head's prediction is not used for decoding.

\textbf{Deep supervision.}
For each intermediate round $t\in\mathcal R$, $\mathcal L_{\mathrm{fault}}^{(t)}$ applies the same corrected fault loss using the shared readout on $\vh_j^{(t)}$. These terms give intermediate states a direct target for posterior estimation before the final round.

\section{Experiments}
\label{sec:experiments}

We evaluate \ours{} across code families and classical backends under circuit-level noise, compare its accuracy, data efficiency and neural inference cost with standalone neural decoding under code-capacity noise, and examine how active neighbourhoods and aggregation affect decoding performance.

\subsection{Setup}
\label{sec:setup}

\textbf{Codes, memory experiments and noise.}
We evaluate ten instances from four families: BB codes BB72, BB108 and BB144 \citep{bravyi2024high}; random quantum Tanner (RQT) codes RQT60 and RQT108, using the benchmark instances released with PropHunt \citep{viszlai2026prophunt}; rotated surface codes at $d=5,7,9$ \citep{fowler2012surface}; and triangular $6.6.6$ colour codes at $d=5,11$ \citep{bombin2006topological}. Each runs $T=d$ syndrome-extraction rounds with noisy final readout under the superconducting-inspired 1000-ns (SI1000) noise model \citep{gidney2021honeycomb}. Circuit constructions and memory bases are in Appendix~\ref{app:circuits} (Tab.~\ref{tab:codes}). The separate code-capacity comparison uses BB72 and BB144 with perfect syndrome measurements and independent categorical Pauli errors; noise probabilities and the test grid are in Appendix~\ref{app:capacity-training}.

\textbf{Backends and baselines.}
We use \emph{BP-OSD} \citep{roffe2020decoding} on BB, Tanner and colour codes, \emph{Relay-BP} \citep{muller2025relay} on all four families, and \emph{MWPM} \citep{higgott2025sparse} on surface codes; standalone \emph{Astra} \citep{maan2025astra} is the code-capacity baseline on BB72 and BB144. Decoder and handoff parameters are in Appendix~\ref{app:backends}.

\textbf{Training and evaluation.}
Each circuit-level model is trained on about $3\times10^6$ online shots sampled at a few error rates and is evaluated on its full test grid, including rates unseen in training, with the corresponding DEM prior in Eq.~(\plaineqref{eq:residual}). Code-capacity models are trained separately with roughly three million samples per learned model for each code (Appendix~\ref{app:training}). Within each comparison, all methods are evaluated on the same fixed test set.

\textbf{Metrics.}
We evaluate logical accuracy using LER ($\downarrow$), backend use using Backend call rate ($\downarrow$), and the additional BP-OSD benefit using OSD call reduction ($\uparrow$) relative to pure BP-OSD; definitions are in Appendix~\ref{app:stats}.

\subsection{Circuit-Level Decoding Performance}
\label{sec:exp-breadth}

\begin{figure}[t]
\centering
\includegraphics[width=0.95\linewidth,trim=0 5 0 5,clip]{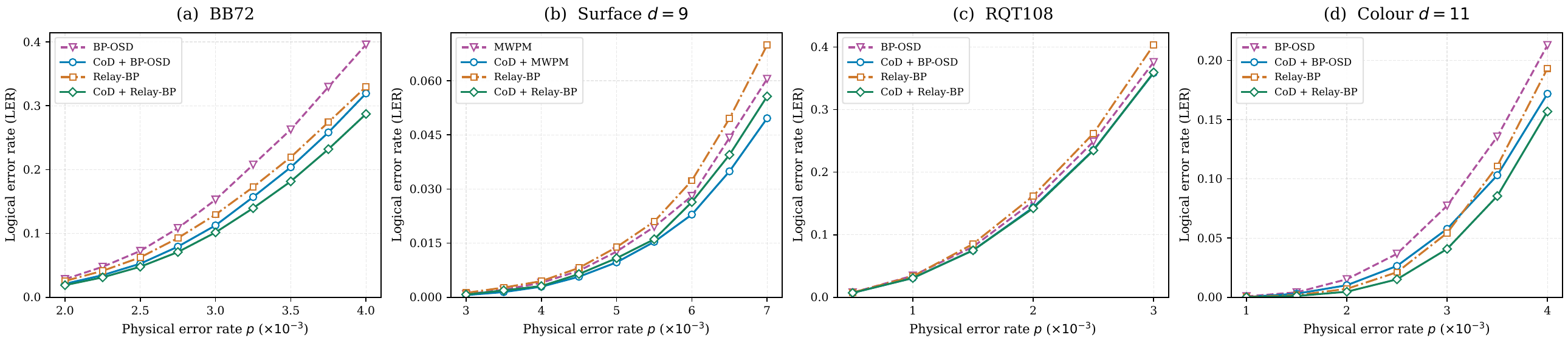}
\par
\caption{Logical error rate ($\downarrow$) versus physical error rate on (a) BB72, (b) the surface code at $d=9$, (c) RQT108 and (d) the colour code at $d=11$ under SI1000 circuit-level noise. Curves show \ours{} and matched pure backends. The remaining six instances are shown in Fig.~\ref{fig:ler-appendix}.}
\label{fig:ler-main}

\end{figure}

\begin{figure}[t]
\centering
\includegraphics[width=0.85\linewidth]{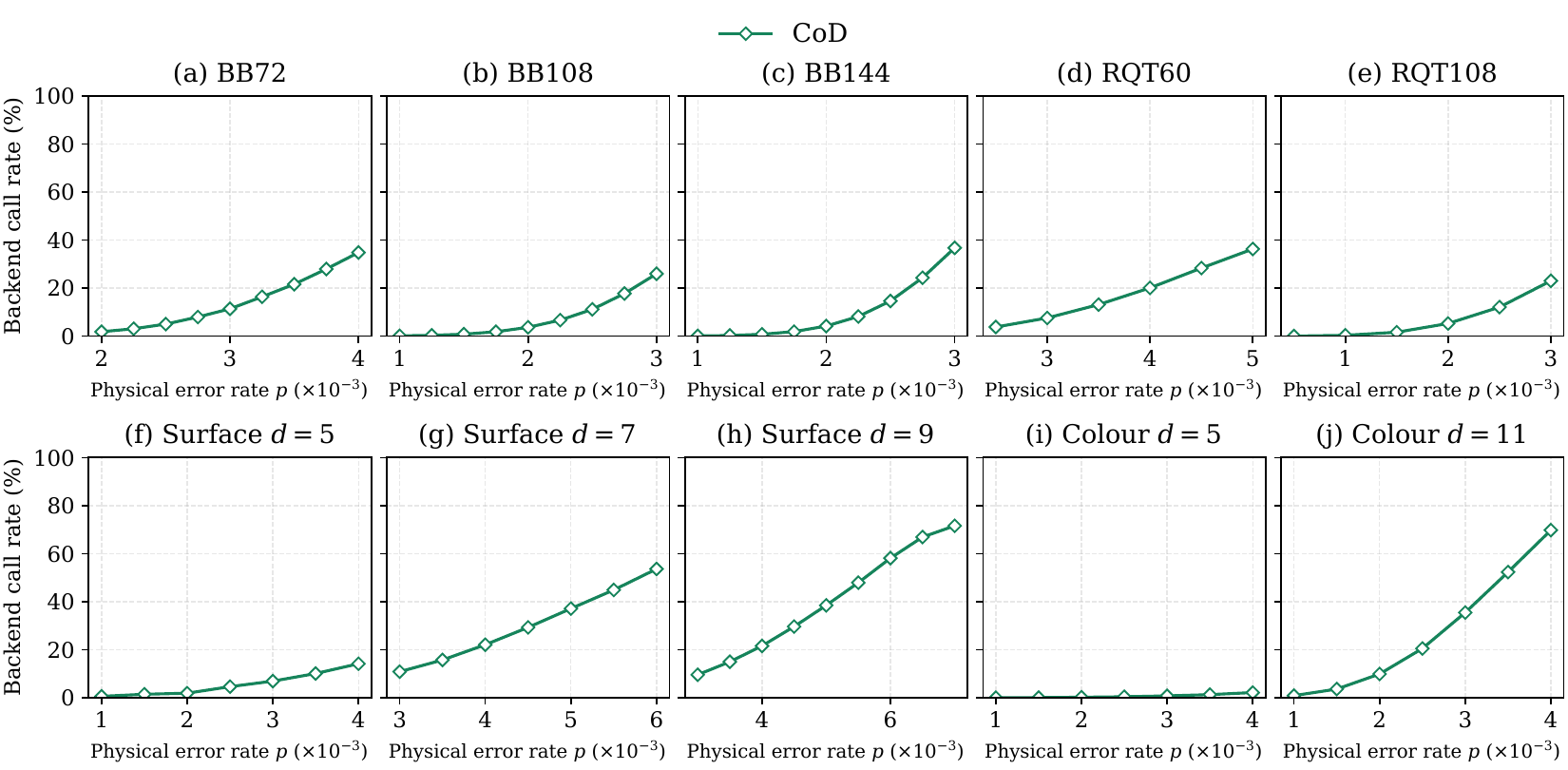}
\par
\caption{Backend call rate ($\downarrow$) versus physical error rate under SI1000 circuit-level noise. Curves show \ours{} for ten code settings, using all shots as denominator. Panels use BP-OSD, except surface codes use MWPM.}
\label{fig:backend-calls}

\end{figure}

Fig.~\ref{fig:ler-main} compares the LER curves of assisted and unassisted decoding across physical error rates for four representative code instances; Fig.~\ref{fig:ler-appendix} gives the remaining six. According to Tab.~\ref{tab:main}, \ours{} lowers the mean LER in \textbf{all 20} code--backend configurations, including \textbf{ten of ten} instances for BP-OSD/MWPM and \textbf{ten of ten} for Relay-BP. Relative LER reductions reach $45.08\%$ for BP-OSD/MWPM and $48.54\%$ for Relay-BP. \ours{} achieves these gains while committing $90.40\%$--$99.85\%$ of shots. Fig.~\ref{fig:backend-calls} shows that backend call rate increases with physical noise, with different trends across code instances. BP-OSD rows additionally report OSD call reduction.

\begin{table}[t]
\centering
\caption{Results at $p=0.002$ under SI1000 noise. $B$ is MWPM for surface codes and BP-OSD otherwise. Results are mean with std across three seeds. $\Delta$LER is relative to the corresponding pure backend. On surface codes, the local-repair parameters are set per backend. Metric definitions are in Appendix~\ref{app:stats}.}
\label{tab:main}
\setlength{\tabcolsep}{2.4pt}
\renewcommand{\arraystretch}{1.3}
\footnotesize
\resizebox{\linewidth}{!}{\begin{tabular}{lrrrrrrrrr}
\toprule
& $B$ & \multicolumn{4}{c}{\ours{}+$B$} & Relay-BP & \multicolumn{3}{c}{\ours{}+Relay-BP} \\
\cmidrule(lr){2-2}\cmidrule(lr){3-6}\cmidrule(lr){7-7}\cmidrule(lr){8-10}
Code & \shortstack{LER\\($\times10^{-2}$)} & \shortstack{LER\\($\times10^{-2}$)} & \shortstack{$\Delta$LER\\(\%)} & \shortstack{Backend call\\rate (\%) $\downarrow$} & \shortstack{OSD call\\reduction (\%) $\uparrow$} & \shortstack{LER\\($\times10^{-2}$)} & \shortstack{LER\\($\times10^{-2}$)} & \shortstack{$\Delta$LER\\(\%)} & \shortstack{Backend call\\rate (\%) $\downarrow$} \\
\midrule
BB72 & $2.840$ & $2.113\!\pm\!0.020$ & $\downarrow25.61$ & $1.69\!\pm\!0.13$ & $78.34\!\pm\!1.83$ & $2.560$ & $1.927\!\pm\!0.034$ & $\downarrow24.71$ & $1.69\!\pm\!0.13$ \\
BB108 & $0.960$ & $0.760\!\pm\!0.032$ & $\downarrow20.83$ & $3.68\!\pm\!0.19$ & $65.95\!\pm\!0.76$ & $0.166$ & $0.113\!\pm\!0.012$ & $\downarrow31.73$ & $3.68\!\pm\!0.19$ \\
BB144 & $0.840$ & $0.461\!\pm\!0.025$ & $\downarrow45.08$ & $4.41\!\pm\!0.37$ & $77.74\!\pm\!1.88$ & $0.136$ & $0.110\!\pm\!0.002$ & $\downarrow19.12$ & $4.41\!\pm\!0.37$ \\
Surface $d=5$ & $0.180$ & $0.149\!\pm\!0.004$ & $\downarrow17.04$ & $1.64\!\pm\!0.22$ & N/A & $0.157$ & $0.139\!\pm\!0.005$ & $\downarrow11.36$ & $3.63\!\pm\!0.81$ \\
Surface $d=7$ & $0.048$ & $0.038\!\pm\!0.003$ & $\downarrow20.28$ & $5.27\!\pm\!3.22$ & N/A & $0.047$ & $0.043\!\pm\!0.001$ & $\downarrow8.55$ & $3.34\!\pm\!0.48$ \\
Surface $d=9$ & $0.011$ & $0.009\!\pm\!0.000$ & $\downarrow17.33$ & $4.10\!\pm\!1.37$ & N/A & $0.030$ & $0.015\!\pm\!0.000$ & $\downarrow48.54$ & $3.27\!\pm\!0.56$ \\
RQT60 & $1.648$ & $1.637\!\pm\!0.031$ & $\downarrow0.69$ & $1.41\!\pm\!0.04$ & $94.30\!\pm\!0.27$ & $1.710$ & $1.628\!\pm\!0.004$ & $\downarrow4.80$ & $1.41\!\pm\!0.04$ \\
RQT108 & $15.314$ & $14.333\!\pm\!0.039$ & $\downarrow6.40$ & $4.79\!\pm\!0.42$ & $88.24\!\pm\!0.80$ & $16.210$ & $14.271\!\pm\!0.036$ & $\downarrow11.96$ & $4.79\!\pm\!0.42$ \\
Colour $d=5$ & $2.898$ & $1.775\!\pm\!0.031$ & $\downarrow38.74$ & $0.15\!\pm\!0.07$ & $98.72\!\pm\!0.57$ & $2.042$ & $1.766\!\pm\!0.028$ & $\downarrow13.52$ & $0.15\!\pm\!0.07$ \\
Colour $d=11$ & $1.526$ & $1.059\!\pm\!0.047$ & $\downarrow30.62$ & $9.60\!\pm\!0.35$ & $82.07\!\pm\!0.83$ & $0.714$ & $0.488\!\pm\!0.018$ & $\downarrow31.65$ & $9.60\!\pm\!0.35$ \\
\bottomrule
\end{tabular}}
\end{table}

\subsection{Code-Capacity Accuracy and Neural Inference Cost}
\label{sec:exp-budget}

\begin{figure}[t]
\centering
\includegraphics[width=0.9\linewidth, trim=0 20 0 2,clip]{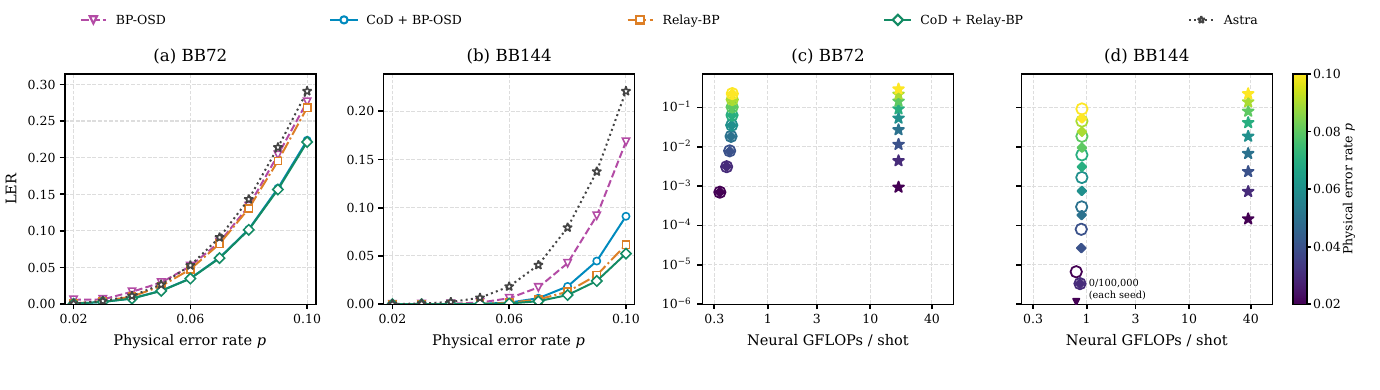}
\par
\caption{Code-capacity experiment. (a)--(b) LER ($\downarrow$) versus physical error rate on BB72 and BB144. (c)--(d) The same LERs versus neural GFLOPs per shot ($\downarrow$); colour indicates $p$, circles denote \ours{}+BP-OSD, diamonds \ours{}+Relay-BP, and stars Astra. Accounting details appear in Appendix~\ref{app:cost}; Tab.~\ref{tab:capacity} reports the LER results. Learned methods report means across three trained models. In the log panels, downward markers indicate zero observed failures.}
\label{fig:budget}

\end{figure}

Tab.~\ref{tab:capacity} reports the code-capacity LER results on BB72 and BB144; Fig.~\ref{fig:budget} relates these results to neural inference cost in billions of FLOPs (GFLOPs).

\begin{table}[t]
\centering
\caption{BB72 and BB144 code-capacity LER ($\times10^{-2}$, $\downarrow$) at physical error rate $p$. Results are mean with std across three seeds. Bold marks the lowest unrounded mean LER within each code and $p$, including ties; $\dagger$ denotes $0/100{,}000$ errors. The bottom row gives the neural inference FLOP ratio $F_{\mathrm{Astra}}/F_{\ours{}}$ ($\uparrow$), shared by both assisted backends.}
\label{tab:capacity}
\setlength{\tabcolsep}{2pt}
\renewcommand{\arraystretch}{1.15}
\resizebox{\linewidth}{!}{\begin{tabular}{@{}l*{9}{c}@{\hspace{8pt}}*{9}{c}@{}}
\toprule
Method & \multicolumn{9}{c}{BB72} & \multicolumn{9}{c}{BB144} \\
\cmidrule(lr){2-10}\cmidrule(l){11-19}
$p$ & 0.02 & 0.03 & 0.04 & 0.05 & 0.06 & 0.07 & 0.08 & 0.09 & 0.10 & 0.02 & 0.03 & 0.04 & 0.05 & 0.06 & 0.07 & 0.08 & 0.09 & 0.10 \\
\midrule
BP-OSD & $0.600$ & $0.653$ & $1.695$ & $2.954$ & $5.195$ & $8.471$ & $13.387$ & $20.375$ & $27.626$ & $0.001$ & $0.008$ & $0.046$ & $0.171$ & $0.617$ & $1.740$ & $4.249$ & $9.169$ & $16.833$ \\[2pt]
\ours{}+BP-OSD & \shortstack{$\mathbf{0.070}$\\$\pm \mathbf{0.004}$} & \shortstack{$\mathbf{0.311}$\\$\pm \mathbf{0.005}$} & \shortstack{$0.787$\\$\pm 0.014$} & \shortstack{$1.837$\\$\pm 0.015$} & \shortstack{$3.526$\\$\pm 0.025$} & \shortstack{$6.348$\\$\pm 0.015$} & \shortstack{$10.224$\\$\pm 0.005$} & \shortstack{$15.828$\\$\pm 0.054$} & \shortstack{$22.369$\\$\pm 0.063$} & \shortstack{$0.001$\\$\pm 0.001$} & \shortstack{$0.000$\\$\pm 0.001$} & \shortstack{$0.008$\\$\pm 0.001$} & \shortstack{$0.030$\\$\pm 0.002$} & \shortstack{$0.166$\\$\pm 0.002$} & \shortstack{$0.622$\\$\pm 0.005$} & \shortstack{$1.840$\\$\pm 0.018$} & \shortstack{$4.472$\\$\pm 0.041$} & \shortstack{$9.113$\\$\pm 0.078$} \\[2pt]
Relay-BP & $0.092$ & $0.419$ & $1.035$ & $2.474$ & $4.769$ & $8.247$ & $13.061$ & $19.531$ & $26.814$ & $\mathbf{0.000}^{\dagger}$ & $\mathbf{0.000}^{\dagger}$ & $0.007$ & $0.047$ & $0.135$ & $0.492$ & $1.291$ & $3.008$ & $6.167$ \\[2pt]
\ours{}+Relay-BP & \shortstack{$\mathbf{0.070}$\\$\pm \mathbf{0.004}$} & \shortstack{$0.315$\\$\pm 0.006$} & \shortstack{$\mathbf{0.767}$\\$\pm \mathbf{0.011}$} & \shortstack{$\mathbf{1.819}$\\$\pm \mathbf{0.008}$} & \shortstack{$\mathbf{3.494}$\\$\pm \mathbf{0.026}$} & \shortstack{$\mathbf{6.288}$\\$\pm \mathbf{0.014}$} & \shortstack{$\mathbf{10.155}$\\$\pm \mathbf{0.014}$} & \shortstack{$\mathbf{15.650}$\\$\pm \mathbf{0.043}$} & \shortstack{$\mathbf{22.131}$\\$\pm \mathbf{0.102}$} & \shortstack{$\mathbf{0.000}^{\dagger}$\\$\pm \mathbf{0.000}$} & \shortstack{$0.000$\\$\pm 0.001$} & \shortstack{$\mathbf{0.003}$\\$\pm \mathbf{0.001}$} & \shortstack{$\mathbf{0.018}$\\$\pm \mathbf{0.003}$} & \shortstack{$\mathbf{0.075}$\\$\pm \mathbf{0.006}$} & \shortstack{$\mathbf{0.310}$\\$\pm \mathbf{0.002}$} & \shortstack{$\mathbf{0.948}$\\$\pm \mathbf{0.011}$} & \shortstack{$\mathbf{2.406}$\\$\pm \mathbf{0.028}$} & \shortstack{$\mathbf{5.243}$\\$\pm \mathbf{0.075}$} \\[2pt]
Astra & \shortstack{$0.093$\\$\pm 0.009$} & \shortstack{$0.437$\\$\pm 0.033$} & \shortstack{$1.142$\\$\pm 0.055$} & \shortstack{$2.684$\\$\pm 0.119$} & \shortstack{$5.295$\\$\pm 0.293$} & \shortstack{$9.119$\\$\pm 0.537$} & \shortstack{$14.321$\\$\pm 0.721$} & \shortstack{$21.405$\\$\pm 0.900$} & \shortstack{$29.073$\\$\pm 1.069$} & \shortstack{$0.015$\\$\pm 0.004$} & \shortstack{$0.072$\\$\pm 0.013$} & \shortstack{$0.233$\\$\pm 0.038$} & \shortstack{$0.669$\\$\pm 0.094$} & \shortstack{$1.834$\\$\pm 0.283$} & \shortstack{$4.063$\\$\pm 0.566$} & \shortstack{$7.945$\\$\pm 1.097$} & \shortstack{$13.750$\\$\pm 1.720$} & \shortstack{$22.079$\\$\pm 2.422$} \\[2pt]
\midrule
$F_{\mathrm{Astra}}/F_{\ours{}}$ & $55.553\times$ & $47.670\times$ & $44.539\times$ & $43.177\times$ & $42.526\times$ & $42.243\times$ & $42.089\times$ & $42.037\times$ & $41.996\times$ & $47.738\times$ & $43.854\times$ & $42.634\times$ & $42.224\times$ & $42.073\times$ & $42.016\times$ & $41.997\times$ & $41.991\times$ & $41.988\times$ \\
\bottomrule
\end{tabular}}
\end{table}

\textbf{Accuracy gains from neural assistance.} On BB144 ($d=12$, $p=0.08$), \ours{} lowers BP-OSD LER from $4.249\%$ to $1.840\%$ and Relay-BP LER from $1.291\%$ to $0.948\%$, relative reductions of $56.7\%$ and $26.6\%$, respectively (Fig.~\ref{fig:budget}).

\textbf{Neural inference cost.}
Both assisted decoders outperform Astra with $42$--$56\times$ fewer neural inference FLOPs (Fig.~\ref{fig:budget}). They share the same neural prediction and forward-pass cost; Appendix~\ref{app:cost} gives the analytical FLOP accounting.

\textbf{Data efficiency.} Roughly three million training shots per model suffice for both assisted decoders to achieve lower mean LERs than Astra at every tested $p$. On BB72 ($d=6$, $p\in\{0.05,0.08,0.10\}$), extending Astra training to thirty million samples, about $10\times$ the data used by \ours{}, does not close the accuracy gap (Fig.~\ref{fig:astra-sweep}).

\subsection{Ablation Studies and Sensitivity Analysis}
\label{sec:exp-anatomy}

We analyse the effects of active-subgraph radius and message aggregation, the reliability of the commit rule, the benefit of backend guidance on deferred shots, and sensitivity to the guidance coefficient $\beta$. These analyses examine the predictor, routing decision and posterior handoff in \ours{}.

Tab.~\ref{tab:subgraph_ablation} analyses the effect of the active-subgraph radius $K$ on decoding performance on BB72 ($d=6$). Sum--max aggregation gives the lowest LER and backend call rate and the highest OSD call reduction among the tested operators (Tab.~\ref{tab:aggregation_ablation}). Appendix~\ref{app:active-ablations} and Appendix~\ref{app:aggregation-ablation} give the architecture comparisons.

Tab.~\ref{tab:main} shows that direct commitment and local repair together bypass the backend on most shots. Tab.~\ref{tab:without-local-repair} compares \ours{} with and without local repair at $p=0.002$. Adding local repair cuts the backend call rate by roughly $75$--$98\%$ across the 20 code--backend pairs and lowers mean LER in 18 of them.

Tab.~\ref{tab:branch-ler} reports committed LER alongside the pure and guided LERs on deferred shots. On the same deferred subsets, guidance lowers mean LER for BP-OSD on six of the seven non-surface instances and for Relay-BP on all ten, showing that neural posteriors remain useful after the hard candidate fails the consistency check. On the colour code ($d=11$, $p=0.002$), the sweep over the guidance coefficient isolates the LER benefit of neural guidance on deferred shots, with committed outputs and routing held fixed (Fig.~\ref{fig:beta-sensitivity}). Appendix~\ref{app:branch-diagnostics} and Appendix~\ref{app:beta-sensitivity} give the branch and guidance analyses.

\FloatBarrier

\section{Related Work}
\label{sec:related}

\subsection{Algorithmic Decoders}\label{sec:algorithmic-decoding}

BP-OSD and MWPM are representative baselines for qLDPC and surface-code decoding, respectively \citep{panteleev2021degenerate,roffe2020decoding,dennis2002topological}. Their scope reflects the fault representation: BP-OSD operates on general parity constraints, whereas MWPM uses a graphlike model. For BB and other qLDPC codes, short cycles and degeneracy hinder BP convergence \citep{poulin2008iterative}, leaving Gaussian elimination and candidate search to resolve difficult syndromes. Localized statistics decoding (LSD) and ambiguity clustering reduce this cost by solving smaller reliability-guided clusters \citep{hillmann2025localized,wolanski2024ambiguity}; Memory BP and Relay-BP instead modify message dynamics to escape trapping configurations \citep{kuo2022degeneracy,muller2025relay}. Their efficiency depends on cluster growth and iteration budgets, making difficult syndromes the main targets for reducing decoding cost.

Colour-code decoders exploit lattice structure to recover matching-based solutions: projection decoders map to three surface codes, and Chromobius uses M\"obius matching \citep{delfosse2014projection,gidney2023circuits}. For surface codes, Sparse Blossom accelerates MWPM by searching the sparse detector graph directly \citep{higgott2025sparse}, while union-find trades some matching accuracy for almost-linear cluster processing \citep{delfosse2021almost}.
A sliding-window neural predecoder can apply local corrections before MWPM or union-find decodes the residual syndrome~\citep{meinerz2022scalable}.
Neural MWPM learns edge weights from the syndrome~\citep{peled2026neuralmatching}.
Renormalisation-group and tensor-network methods offer another trade-off, approximating logical inference through coarse graining or network contraction at adjustable computational cost \citep{duclos2010fast,bravyi2014efficient}. These methods benefit from code-specific geometry; their reductions do not directly provide a decoder for general BB fault models.
By estimating fault probabilities directly on the DEM, \ours{} can serve as a backend-agnostic predecoder for DEM-based decoders.

\subsection{Neural Decoders}\label{sec:neural-decoding}

For qLDPC codes, Neural BP and Astra learn message updates on the Tanner graph, making parity-check connectivity part of the architecture \citep{liu2019neural,maan2025astra}. Graph neural networks (GNNs) can also learn feedback between BP runs or replace the update rules with recurrent graph processing \citep{gong2024graph,ninkovic2024decoding}. This alignment supports reuse across code sizes, but inference still requires repeated neural computation. On BB codes, a code-aware recurrent transformer improves on BP-OSD for BB72 but loses that advantage on BB144 despite hundreds of millions of training examples \citep{blue2026machine}. GraphQEC combines graph-based and temporal inference across BB, colour and surface codes, while reporting rapidly growing data requirements with block length \citep{hu2025graphqec}. Thus encoding code structure in the network helps broaden applicability, but does not by itself resolve training and inference costs.

For surface codes, AlphaQubit is a representative approach based on recurrent transformers and experimental fine-tuning \citep{bausch2024learning}. Like long short-term memory (LSTM) and detector-graph models \citep{baireuther2018correlated,lange2025data}, it predicts logical outcomes from syndrome histories. This output formulation \citep{varsamopoulos2020comparing} avoids the repeated syndrome-compatible sampling of early probabilistic decoders \citep{torlai2017neural,krastanov2017probabilistic}, but does not directly supply fault marginals for backend guidance. AlphaQubit~2 also reports real-time decoding for surface and colour codes, with a smaller model trading accuracy for speed \citep{senior2025scalable}. AlphaQubit's reported pretraining budgets range from hundreds of millions to billions of examples \citep{bausch2024learning}.

\ours{} uses a compact predictor on active DEM subgraphs to supply fault posteriors for both syndrome-checked commitment and backend guidance. Algorithmic search is then reserved for shots whose learned candidates fail the consistency check, making computation depend on whether the current syndrome has already been resolved.

\section{Conclusion}
\label{sec:conclusion}

In summary, we present a lightweight, syndrome-verified, and backend-guiding neural pre-decoder (\ours{}) for circuit-level quantum error correction. It uses local neural message passing, commits only after full-DEM syndrome verification, and guides deferred decoding with learned posteriors. With approximately $3\times10^{6}$ training shots per circuit-level model, it reduces mean LER by up to $48.5\%$ and backend calls by $90.4$--$99.8\%$ at $p=0.002$ across ten instances, four code families and three backends. On BB72 and BB144 under code-capacity noise, it achieves lower mean LER than a standard graph neural decoder with roughly three million training shots and $42$--$56\times$ fewer neural inference FLOPs.

\clearpage
\appendix

\section{Experimental Setup and Evaluation Protocol}
\label{app:protocol}
The circuit-level and code-capacity experiments in Section~\ref{sec:setup} use distinct noise models and separately trained neural predictors. Both use the metrics and statistical conventions below.

\subsection{Code Instances, Circuits, and DEMs}
\label{app:circuits}

\begin{table}[htbp]
\centering
\small
\caption{Code instances, memory experiments and the backends each is evaluated with. $T$ is the number of syndrome-extraction rounds; $D$ and $m$ are the numbers of detectors and error mechanisms of the instance's DEM.}
\label{tab:codes}
\setlength{\tabcolsep}{3pt}
\resizebox{0.76\linewidth}{!}{\begin{tabular}{llcrrrcl}
\toprule
Family & Instance & $[[n,k,d]]$ & $T$ & $D$ & $m$ & Basis & Backends \\
\midrule
BB                & BB72  & $[[72,12,6]]$   & 6  & 252 & 2232 & $Z$ & BP-OSD, Relay-BP \\
                  & BB108 & $[[108,8,10]]$  & 10 & 594 & 5508 & $Z$ & BP-OSD, Relay-BP \\
                  & BB144 & $[[144,12,12]]$ & 12 & 936 & 8784 & $Z$ & BP-OSD, Relay-BP \\
\midrule
Quantum Tanner    & RQT60  & $[[60,2,6]]$   & 6  & 210 & 1140 & $X$ & BP-OSD, Relay-BP \\
                  & RQT108 & $[[108,18,4]]$ & 4  & 240 & 2004 & $X$ & BP-OSD, Relay-BP \\
\midrule
Surface           & $d=5$ & $[[25,1,5]]$ & 5 & 120 & 1677 & $Z$ & MWPM, Relay-BP \\
                  & $d=7$ & $[[49,1,7]]$ & 7 & 336 & 5471 & $Z$ & MWPM, Relay-BP \\
                  & $d=9$ & $[[81,1,9]]$ & 9 & 720 & 12705 & $Z$ & MWPM, Relay-BP \\
\midrule
Colour            & $d=5$  & $[[19,1,5]]$  & 5  & 54 & 339 & $Z$ & BP-OSD, Relay-BP \\
                  & $d=11$ & $[[91,1,11]]$ & 11 & 540 & 4238 & $Z$ & BP-OSD, Relay-BP \\
\bottomrule
\end{tabular}}
\end{table}
The BB check matrices are constructed from $\mA=\xi^3+\eta+\eta^2$ and $\mB=\eta^3+\xi+\xi^2$ in commuting cyclic-shift variables $\xi,\eta$, with cyclic orders $(6,6)$, $(9,6)$ and $(12,6)$ for BB72, BB108 and BB144, respectively, following \citet{bravyi2024high}. The quantum Tanner parity-check matrices are taken from the public PropHunt benchmark artifact \citep{viszlai2026prophunt}, using the $[[60,2,6]]$ and $[[108,18,4]]$ instances. The triangular 6.6.6 colour-code matrices are constructed from the open-boundary plaquette incidence pattern and supplied to qLDPC as CSS checks.

BB and colour circuits use the edge-colouring syndrome-extraction schedule in \texttt{qLDPC} version 0.2.9. Quantum Tanner circuits use the same package's edge-colouring schedule without inter-layer \texttt{TICK} instructions. Surface circuits use Stim's generated rotated $Z$-memory schedule \citep{gidney2021stim}. All instances use $T=d$ rounds and a noisy final readout round. Quantum Tanner codes store a logical $X$ basis state; all other instances store a logical $Z$ basis state (Tab.~\ref{tab:codes}).

\paragraph{Noise and physical error rates.}
All circuits use SI1000 noise \citep{gidney2021honeycomb}. The LER curves in Fig.~\ref{fig:ler-main} and Fig.~\ref{fig:ler-appendix} use six to nine equally spaced values of $p$ per instance, spanning the region below and around each instance's pseudo-threshold. Tab.~\ref{tab:main} instead evaluates all ten instances at the common rate $p=0.002$. For every $p$, the circuit, DEM and priors $\vpi$ are rebuilt; all decoders and pre-decoders read the same DEM.

The detector count $D$ and mechanism count $m$ in Tab.~\ref{tab:codes} are taken from the fixed circuit DEMs generated at $p=0.002$, without splitting error mechanisms into smaller components. We merge mechanisms that trigger the same detectors and flip the same logical observables, and count each merged group once in $m$. Each merged group is assigned the probability that an odd number of its constituent mechanisms occur, since their effects cancel in pairs.

\subsection{Code-Capacity Setting and Representation}
\label{app:capacity-training}
The code-capacity experiments use perfect syndrome measurements and independent categorical Pauli errors across data qubits.

Specifically, each data qubit has $P(X)=0.34p$, $P(Y)=0.32p$, $P(Z)=0.34p$, and $P(I)=1-p$, independently across qubits. Every method is evaluated at $p\in\{0.02,0.03,\ldots,0.10\}$ on BB72 ($d=6$) and BB144 ($d=12$).

This setting scores both $X$ and $Z$ logical components, so $\vy^{\mathrm{logical}},\hat{\vy}^{\mathrm{logical}}\in\sF_2^{2k}$ and $\mL\in\sF_2^{2k\times m}$. Accordingly, the logical-incidence entries in Eq.~(\plaineqref{eq:mechanism-features}) extend through $L_{2k,j}$, giving $\vx_j^{\mathrm m}\in\mathbb R^{2k+2}$ and $\mE_{\mathrm m},\mU_{\mathrm m}\in\mathbb R^{d_{\mathrm h}\times(2k+2)}$. The auxiliary logical head predicts $2k$ components; detector features remain four-dimensional and node states retain width $d_{\mathrm h}$. Here $m$ denotes the number of binary fault components in the code-capacity representation; $k$ still denotes the number of encoded logical qubits.

\subsection[Neural Implementation and Training]{Neural Implementation and Training}
\label{app:training}
\paragraph{Circuit-level models.}
All circuit-level instances use AdamW with learning rate $3\times10^{-4}$, weight decay $10^{-4}$, effective batch size 256, gradient-norm clipping at 1.0 and bfloat16 mixed precision. Microbatch sizes range from 16 to 256 according to memory requirements, with gradient accumulation maintaining the effective batch size. Each model is trained on approximately $3\times10^{6}$ shots sampled online. The shared network uses hidden width 96, $R=10$ recurrent rounds, $K=2$ active subgraphs, sum--max aggregation and prior-logit feature scale $\alpha_{\pi}=0.1$. Deep supervision is applied at rounds 4 and 7; the loss coefficients are $\lambda_{\rm obs}=\lambda_{\rm deep}=0.3$, with positive-class weight capped at $w_{\max}=100$.

For max aggregation, target nodes are grouped into degree ranges with power-of-two upper bounds. Neighbour states are padded to each bucket's width, padding entries are masked with $-\infty$, and a dense reduction computes the coordinatewise maxima. The bucket layout is reused across recurrent rounds within each forward pass.

\paragraph{Code-capacity models.}
Both BB72 and BB144 use roughly three million training samples per learned model. Training physical error rates are sampled uniformly from $[0,0.15)$ for BB72 and $[0,0.18)$ for BB144, with independent categorical Pauli errors in the proportions $X/Y/Z=0.34/0.32/0.34$ and perfect syndrome measurements.

We use the original Astra model and follow its official implementation \citep{maan2025astra}, with the training-data budgets described above. The trained models are fixed across all test error rates. Tab.~\ref{tab:capacity} compares all learned models at this common budget; Appendix~\ref{app:astra-sweep} extends Astra training to thirty million samples.

\subsection[Baseline Decoders and Handoff Configurations]{Baseline Decoders and Handoff Configurations}
\label{app:backends}
Each circuit-level instance uses the two backends listed in Tab.~\ref{tab:codes}. BP-OSD runs min-sum BP with order-$0$ OSD on BB and colour codes, and product-sum BP with combination-sweep OSD of order $60$ on quantum Tanner codes. Within each comparison, the pure and assisted BP-OSD decoders use the same backend configuration. Relay-BP uses the authors' implementation with its standard 101-leg configuration and no OSD fallback \citep{muller2025relay}. MWPM uses PyMatching on the decomposed surface-code DEM \citep{higgott2025sparse}.

\ours{} uses one candidate at threshold one half. Prior blending for BP-OSD and MWPM uses $\beta=0.25$; Relay-BP uses the conditioned search of Section~\ref{sec:defer}.

\subsection{Evaluation Metrics}
\label{app:stats}
\paragraph{Logical failure per complete memory experiment.}
Following the whole-experiment convention of \citet{blue2026machine}, let $\vy_i^{\mathrm{logical}},\hat{\vy}_i^{\mathrm{logical}}\in\sF_2^{k}$ denote the true and predicted vectors of measured logical observables on shot $i$, and let $N$ be the number of evaluated shots. We use
\begin{equation}
\widehat P_{\mathrm{fail}}=\frac{1}{N}\sum_{i=1}^{N}\mathbf{1}[\hat{\vy}_i^{\mathrm{logical}}\ne \vy_i^{\mathrm{logical}}].
\label{eq:shot-ler}
\end{equation}
Thus, multiple incorrect observables on one shot count as one failure. All evaluated shots are retained, including nonconverged backend predictions.

The code-capacity LER ($\downarrow$) counts shots with any incorrect logical component in the raw prediction. Nonconverged outputs are retained. Tab.~\ref{tab:capacity} shows LER in units of $10^{-2}$.

\paragraph{Backend call rate and OSD call reduction.}
For a trained model $\nu$, let $c_{i\nu}$ indicate whether the pre-decoder commits shot $i$, and $o_{i\nu}$ indicate whether BP-OSD invokes OSD on that shot. Backend call rate is
\begin{equation}
 B_\nu=\frac{1}{N}\sum_{i=1}^N(1-c_{i\nu}).
\label{eq:main-call-rates}
\end{equation}
It counts deferred shots out of all test shots and equals one minus the commit fraction. Pure backends have $B_0=1$. Relay-BP counts each routed shot once, irrespective of internal search branches.

For BP-OSD, define the auxiliary absolute OSD call rate $O_\nu=N^{-1}\sum_{i=1}^N o_{i\nu}$ and let $O_0$ be its measured value for pure BP-OSD on the identical shots with the same backend configuration. The reported OSD call reduction (percent) is
\begin{equation}
 R^{\mathrm{OSD}}_\nu=100\left(1-\frac{O_\nu}{O_0}\right).
\label{eq:main-call-reductions}
\end{equation}
Here $O_\nu\le B_\nu$.

\FloatBarrier
\setlength{\floatsep}{8pt plus 2pt minus 2pt}
\setlength{\textfloatsep}{10pt plus 2pt minus 2pt}
\setlength{\intextsep}{8pt plus 2pt minus 2pt}
\setlength{\abovecaptionskip}{6pt}
\setlength{\belowcaptionskip}{3pt}
\makeatletter
\let\appendixmakecaption\@makecaption
\long\def\@makecaption#1#2{\begingroup\small\appendixmakecaption{#1}{#2}\endgroup}
\makeatother
\section{Additional Circuit-Level Results}
\label{app:results}
The circuit-level evaluation in Section~\ref{sec:exp-breadth} spans ten instances. Fig.~\ref{fig:ler-appendix} completes the error-rate curves, and Tab.~\ref{tab:main-calls} records the absolute rates underlying the main table's OSD call reductions. Appendix~\ref{app:bp-osd-budget} varies the BP iteration limit and OSD order on BB144 and the distance-11 colour code.

\subsection[Performance on the Remaining Code Instances]{Performance on the Remaining Code Instances}
\label{app:remaining-instances}
\begin{figure}[htbp]
\centering
\includegraphics[width=\linewidth]{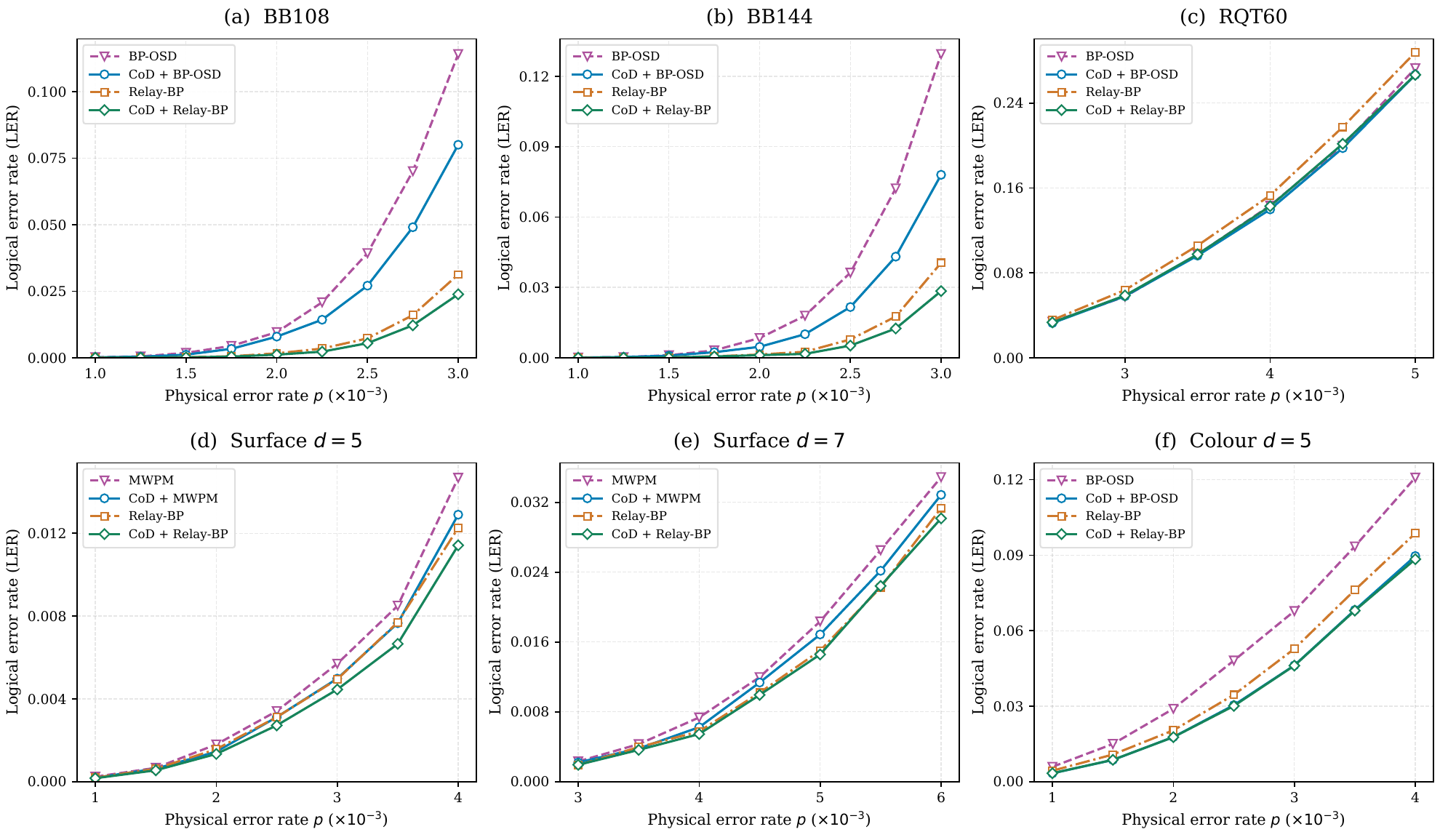}
\par
\caption{Logical error rate ($\downarrow$) versus physical error rate on the six instances not shown in Fig.~\ref{fig:ler-main}: (a) BB108, (b) BB144, (c) RQT60, (d)--(e) the surface code at $d=5$ and $d=7$, and (f) the colour code at $d=5$, under SI1000 circuit-level noise. Each panel compares the two backends of the instance with and without \ours{} in front, evaluated on the same shots.}
\label{fig:ler-appendix}

\end{figure}

The remaining instances are BB108 ($d=10$), BB144 ($d=12$), RQT60 ($d=6$), the surface code at $d=5,7$, and the colour code at $d=5$. Fig.~\ref{fig:ler-appendix} compares assisted and unassisted decoding across each instance's physical error-rate grid under SI1000 noise.

Tab.~\ref{tab:main} gives the paired comparisons; Appendix~\ref{app:branch-diagnostics} examines the commit and defer contributions on those populations.

With local repair, the backend call rate fell at every tested point, including from $70.88\%$ to $36.75\%$ on BB144 ($d=12$, $p=0.003$) with Relay-BP.

\FloatBarrier
\subsection[Supporting Backend-Use Measurements]{Supporting Backend-Use Measurements}
\label{app:main-call-rates}
Tab.~\ref{tab:main-calls} records the absolute OSD rates used to compute Tab.~\ref{tab:main}; these auxiliary quantities are distinct from OSD call reduction. The rates use all shots and the same BP-OSD settings, following Appendix~\ref{app:stats}. All pure backends have a 100\% backend call rate. OSD is not applicable to MWPM or Relay-BP.
\begin{table}[htbp]
\centering
\small
\caption{Supporting absolute rates (percent) and test-set sizes at $p=0.002$ for Tab.~\ref{tab:main}. Results are mean with std across three seeds. Backend call rates refer to \ours{}+$B$, where $B$ is MWPM for surface codes and BP-OSD otherwise.}
\label{tab:main-calls}
\setlength{\tabcolsep}{5pt}
\begin{tabular}{lrrrr}
\toprule
Code & Shots & \shortstack{Pure BP-OSD\\OSD call rate} & \shortstack{\ours{}+$B$\\Backend call rate} & \shortstack{\ours{}+BP-OSD\\OSD call rate} \\
\midrule
BB72 & 50,000 & 3.734 & $1.687\!\pm\!0.129$ & $0.809\!\pm\!0.068$ \\
BB108 & 50,000 & 5.794 & $3.681\!\pm\!0.189$ & $1.973\!\pm\!0.044$ \\
BB144 & 50,000 & 9.154 & $4.410\!\pm\!0.371$ & $2.038\!\pm\!0.172$ \\
Surface $d=5$ & 200,000 & N/A & $1.6410\!\pm\!0.2198$ & N/A \\
Surface $d=7$ & 250,000 & N/A & $5.2689\!\pm\!3.2156$ & N/A \\
Surface $d=9$ & 950,000 & N/A & $4.0986\!\pm\!1.3685$ & N/A \\
RQT60 & 50,000 & 22.300 & $1.414\!\pm\!0.037$ & $1.270\!\pm\!0.060$ \\
RQT108 & 50,000 & 32.570 & $4.790\!\pm\!0.423$ & $3.829\!\pm\!0.261$ \\
Colour $d=5$ & 50,000 & 8.364 & $0.151\!\pm\!0.075$ & $0.107\!\pm\!0.048$ \\
Colour $d=11$ & 50,000 & 48.244 & $9.603\!\pm\!0.351$ & $8.652\!\pm\!0.398$ \\
\bottomrule
\end{tabular}
\end{table}

\FloatBarrier
\section{Code-Capacity Comparison and Neural Inference Cost}
\label{app:capacity-results}
Tab.~\ref{tab:capacity} reports the BB72 and BB144 code-capacity LERs across $p=0.02$--$0.10$, with methods in rows and the neural inference FLOP ratio in the bottom row. Fig.~\ref{fig:budget} pairs these LERs with neural computation in Section~\ref{sec:exp-budget}. The noise model, training data and statistical scope are specified in Appendix~\ref{app:capacity-training}, Appendix~\ref{app:training}. Appendix~\ref{app:neural-comparisons} compares the quantum error correction code transformer (QECCT) and Astra+OSD.

\subsection{Neural Inference FLOP Accounting}
\label{app:cost}
For the code-capacity comparison in Fig.~\ref{fig:budget}, neural FLOPs are analytical forward-pass counts with one multiply-accumulate counted as two operations. We count affine weight products and GRU gate matrices across the executed inference iterations. For \ours{}, the count uses the mean active graph sizes over all 100,000 test shots at each $p$. Astra follows the official implementation throughout, and its counted neural cost is constant across $p$ for each code. Both assisted backends share the same neural-forward cost.

Both methods are counted under the same rule: neural matrix computation only, excluding element-wise and classical backend operations.

On BB72, \ours{} requires $0.34$--$0.45$ neural GFLOPs per shot, compared with $18.87$ for Astra, a $42$--$56\times$ reduction. On BB144, the corresponding costs are $0.79$--$0.90$ versus $37.74$ GFLOPs, a $42$--$48\times$ reduction at matched physical error rates.

\subsection{Sensitivity to Astra's Training-Data Budget}
\label{app:astra-sweep}

\begin{figure}[htbp]
\centering
\includegraphics[width=\linewidth]{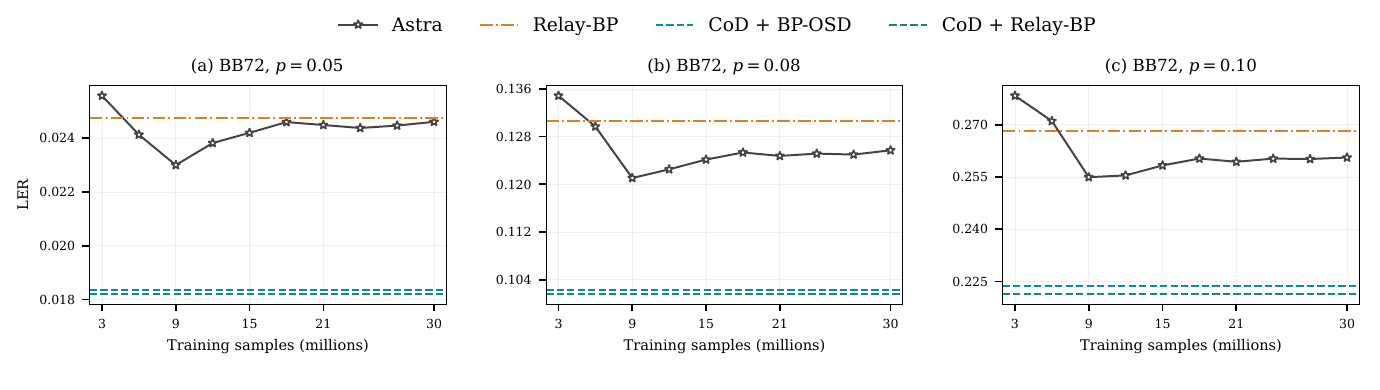}
\caption{Astra on BB72 ($d=6$) under code-capacity noise as a function of training samples, from three to thirty million, at $p\in\{0.05,0.08,0.10\}$. Horizontal lines show pure Relay-BP and mean LERs across three trained models for each of the two assisted backends from Tab.~\ref{tab:capacity}.}
\label{fig:astra-sweep}
\end{figure}

Fig.~\ref{fig:astra-sweep} evaluates one continuous BB72 Astra training trajectory from three million to thirty million samples using the published architecture. From three to nine million samples, LER decreases by 10.1\%, 10.2\% and 8.4\% at the three respective error rates, averaging about 9.6\%. The lowest observed LER occurs at nine million samples at all three rates, about three times the training budget of \ours{}. With further training, LER plateaus slightly above these minima. The later LERs lie at or slightly below pure Relay-BP and above both \ours{}+BP-OSD and \ours{}+Relay-BP trained on roughly three million samples (Tab.~\ref{tab:capacity}).

\FloatBarrier
\section{Mechanism Analysis and Ablation Studies}
\label{app:ablations}

The analysis in Section~\ref{sec:exp-anatomy} follows the decoding pipeline. The scope, aggregation and guidance coefficient comparisons use \ours{}. Active-subgraph and aggregation comparisons assess the predictor in Section~\ref{sec:model}; routing diagnostics examine the commit rule in Section~\ref{sec:commit}; deferred-shot comparisons and the sweep over the guidance coefficient assess the handoff in Section~\ref{sec:defer}.

\subsection[Active-Subgraph Scope]{Active-Subgraph Scope}
\label{app:active-ablations}

We compare full-graph message passing with $K$-hop active subgraphs for $K\in\{1,2,3\}$ on BB72 ($d=6$) under six-round SI1000 circuit-level memory noise at $p\in\{0.002,0.0025,0.004\}$. The comparison fixes the dual-GRU architecture, sum--max aggregation, and the local repair budgets. BP-OSD uses at most 300 BP iterations, OSD-0, and guidance coefficient $\beta=0.25$.

\begin{table*}[htbp]
\centering
\caption{Subgraph scope ablation on BB72 ($d=6$) at $p\in\{0.002,0.0025,0.004\}$. OSD call reduction uses matched pure BP-OSD. Training speedups are relative to the full graph. Bold denotes the best measured metric per noise setting.}
\label{tab:subgraph_ablation}
\small
\setlength{\tabcolsep}{5pt}
\resizebox{0.80\linewidth}{!}{\begin{tabular}{lrrrrr}
\toprule
Subgraph & $p$ & LER ($\times10^{-2}$) $\downarrow$ & \shortstack{OSD call\\reduction (\%) $\uparrow$} & \shortstack{Backend call\\rate (\%) $\downarrow$} & Train speedup $\uparrow$ \\
\midrule
\multirow{3}{*}{Full graph} & 0.0020 & $\mathbf{2.1180}$ & 76.7542 & 1.8740 & \multirow{3}{*}{$1.00\times$} \\
 & 0.0025 & 5.3295 & 70.6965 & 5.1080 &  \\
 & 0.0040 & 31.7520 & 44.9700 & 33.9380 &  \\
\midrule
\multirow{3}{*}{$K=1$} & 0.0020 & 2.1720 & 72.7906 & 2.5780 & \multirow{3}{*}{$\mathbf{11.81\times}$} \\
 & 0.0025 & 5.4025 & 66.7549 & 6.1090 &  \\
 & 0.0040 & 32.0680 & 42.5981 & 35.8560 &  \\
\midrule
\multirow{3}{*}{$K=2$} & 0.0020 & 2.1200 & 76.6470 & 1.8240 & \multirow{3}{*}{$5.83\times$} \\
 & 0.0025 & $\mathbf{5.2695}$ & 70.1278 & 5.0060 &  \\
 & 0.0040 & 31.9300 & 43.3888 & 34.8240 &  \\
\midrule
\multirow{3}{*}{$K=3$} & 0.0020 & 2.1380 & $\mathbf{78.0396}$ & $\mathbf{1.4760}$ & \multirow{3}{*}{$5.54\times$} \\
 & 0.0025 & 5.3660 & $\mathbf{72.0198}$ & $\mathbf{4.2850}$ &  \\
 & 0.0040 & $\mathbf{31.5860}$ & $\mathbf{47.7145}$ & $\mathbf{31.2420}$ &  \\
\bottomrule
\end{tabular}
}
\end{table*}

Tab.~\ref{tab:subgraph_ablation} analyses the effect of the $K$-hop radius on decoding performance and training cost.

\FloatBarrier
\subsection[Message Aggregation]{Message Aggregation}
\label{app:aggregation-ablation}

We compare sum-only, max-only, and concatenated sum--max aggregation on BB72 ($d=6$) at $p=0.0025$ under six-round SI1000 circuit-level memory noise. The comparison fixes the $K=2$ active subgraph and dual-GRU architecture, with the same local repair and BP-OSD configuration as in the subgraph-scope comparison.

\begin{table}[H]
\centering
\caption{Aggregation ablation on BB72 ($d=6$) at $p=0.0025$: $K$-hop active subgraphs with $K=2$. OSD call reduction uses the matched pure BP-OSD baseline. Bold denotes the best measured value.}
\label{tab:aggregation_ablation}
\small
\setlength{\tabcolsep}{4pt}
\begin{tabular}{lrrr}
\toprule
Aggregation & LER ($\times10^{-2}$) $\downarrow$ & \shortstack{Backend call\\rate (\%) $\downarrow$} & \shortstack{OSD call\\reduction (\%) $\uparrow$} \\
\midrule
Sum only & 5.5840 & 5.5905 & 64.8460 \\
Max only & 5.6340 & 7.5925 & 61.3154 \\
Sum + max & $\mathbf{5.2695}$ & $\mathbf{5.0060}$ & $\mathbf{70.1278}$ \\
\bottomrule
\end{tabular}
\end{table}

Tab.~\ref{tab:aggregation_ablation} shows that sum--max aggregation achieves the lowest LER and backend call rate, together with the highest OSD call reduction. Relative to sum-only and max-only aggregation, it reduces LER by approximately $5.6\%$ and $6.5\%$, respectively; its OSD call reduction relative to pure BP-OSD is $70.13\%$. These results support combining sum and max aggregation in the final model.
\FloatBarrier
\subsection[Commit Reliability and Deferred Guidance]{Commit Reliability and Deferred Guidance}
\label{app:branch-diagnostics}
Tab.~\ref{tab:branch-ler} separates the commit and defer contributions of \ours{} on the populations and training seeds used in the corresponding entries in Tab.~\ref{tab:main}.

\begin{table}[htbp]
\centering
\caption{Committed and deferred LER ($\times10^{-2}$, $\downarrow$) at $p=0.002$ under SI1000 noise. Results are mean with std across three seeds. Within each method row, Pure backend and \ours{} use identical shots in each branch. \ours{} uses final accepted outputs on committed shots and guided backend outputs on deferred shots.}
\label{tab:branch-ler}
\small
\setlength{\tabcolsep}{5pt}
\renewcommand{\arraystretch}{1.12}
\resizebox{\linewidth}{!}{\begin{tabular}{llrrrr}
\toprule
\multirow{2}{*}{Code} & \multirow{2}{*}{Method} & \multicolumn{2}{c}{Committed shots} & \multicolumn{2}{c}{Deferred shots} \\
\cmidrule(lr){3-4}\cmidrule(lr){5-6}
 & & Pure backend & \ours{} & Pure backend & \ours{} \\
\midrule
\multirow{2}{*}{BB72} & BP-OSD & $1.9861\!\pm\!0.0554$ & $1.4226\!\pm\!0.0386$ & $52.6418\!\pm\!0.7834$ & $42.3377\!\pm\!0.5115$ \\
 & Relay-BP & $1.9665\!\pm\!0.0446$ & $1.4226\!\pm\!0.0386$ & $37.1699\!\pm\!1.0278$ & $31.4343\!\pm\!2.3897$ \\
\addlinespace[2pt]
\multirow{2}{*}{BB108} & BP-OSD & $0.2153\!\pm\!0.0119$ & $0.0125\!\pm\!0.0021$ & $20.4917\!\pm\!1.3488$ & $20.3440\!\pm\!1.1206$ \\
 & Relay-BP & $0.0263\!\pm\!0.0012$ & $0.0125\!\pm\!0.0021$ & $3.8269\!\pm\!0.1697$ & $2.7473\!\pm\!0.2021$ \\
\addlinespace[2pt]
\multirow{2}{*}{BB144} & BP-OSD & $0.2475\!\pm\!0.0312$ & $0.0300\!\pm\!0.0052$ & $13.7066\!\pm\!0.4855$ & $9.8313\!\pm\!0.4562$ \\
 & Relay-BP & $0.0377\!\pm\!0.0020$ & $0.0300\!\pm\!0.0052$ & $2.2757\!\pm\!0.1459$ & $1.8496\!\pm\!0.1331$ \\
\addlinespace[2pt]
\multirow{2}{*}{Surface $d=5$} & MWPM & $0.0835\!\pm\!0.0038$ & $0.0634\!\pm\!0.0066$ & $6.0180\!\pm\!0.6400$ & $5.3552\!\pm\!0.6152$ \\
 & Relay-BP & $0.0353\!\pm\!0.0052$ & $0.0360\!\pm\!0.0045$ & $3.4844\!\pm\!0.6837$ & $2.9448\!\pm\!0.4697$ \\
\addlinespace[2pt]
\multirow{2}{*}{Surface $d=7$} & MWPM & $0.0174\!\pm\!0.0048$ & $0.0146\!\pm\!0.0039$ & $0.6994\!\pm\!0.2511$ & $0.5196\!\pm\!0.1473$ \\
 & Relay-BP & $0.0219\!\pm\!0.0017$ & $0.0234\!\pm\!0.0046$ & $0.7722\!\pm\!0.0664$ & $0.6074\!\pm\!0.1007$ \\
\addlinespace[2pt]
\multirow{2}{*}{Surface $d=9$} & MWPM & $0.0035\!\pm\!0.0003$ & $0.0028\!\pm\!0.0004$ & $0.1884\!\pm\!0.0580$ & $0.1577\!\pm\!0.0518$ \\
 & Relay-BP & $0.0116\!\pm\!0.0003$ & $0.0025\!\pm\!0.0004$ & $0.5836\!\pm\!0.0824$ & $0.4049\!\pm\!0.0684$ \\
\addlinespace[2pt]
\multirow{2}{*}{RQT60} & BP-OSD & $1.4167\!\pm\!0.0232$ & $1.3957\!\pm\!0.0290$ & $17.7724\!\pm\!1.5430$ & $18.4207\!\pm\!1.4681$ \\
 & Relay-BP & $1.4525\!\pm\!0.0273$ & $1.3957\!\pm\!0.0290$ & $19.6665\!\pm\!1.9397$ & $17.8412\!\pm\!2.3936$ \\
\addlinespace[2pt]
\multirow{2}{*}{RQT108} & BP-OSD & $13.3113\!\pm\!0.1194$ & $12.3646\!\pm\!0.1162$ & $55.1924\!\pm\!1.3563$ & $53.4945\!\pm\!0.8283$ \\
 & Relay-BP & $14.1648\!\pm\!0.1270$ & $12.3646\!\pm\!0.1162$ & $56.9326\!\pm\!1.4965$ & $52.2613\!\pm\!1.6493$ \\
\addlinespace[2pt]
\multirow{2}{*}{Colour $d=5$} & BP-OSD & $2.8403\!\pm\!0.0202$ & $1.7139\!\pm\!0.0540$ & $44.5484\!\pm\!11.4202$ & $44.4024\!\pm\!6.4798$ \\
 & Relay-BP & $1.9903\!\pm\!0.0277$ & $1.7139\!\pm\!0.0540$ & $35.4541\!\pm\!2.2792$ & $34.9383\!\pm\!4.6287$ \\
\addlinespace[2pt]
\multirow{2}{*}{Colour $d=11$} & BP-OSD & $0.5176\!\pm\!0.0481$ & $0.1246\!\pm\!0.0064$ & $11.0157\!\pm\!0.1227$ & $9.8565\!\pm\!0.5025$ \\
 & Relay-BP & $0.2316\!\pm\!0.0155$ & $0.1246\!\pm\!0.0064$ & $5.2587\!\pm\!0.2028$ & $3.9152\!\pm\!0.2822$ \\
\bottomrule
\end{tabular}}
\end{table}

\paragraph{Branch definitions.}
For each trained model and backend configuration evaluated on $N$ shots, let $\mathcal I_{\mathrm{commit}}$ contain all shots accepted either directly or after local repair, and let $\mathcal I_{\mathrm{defer}}$ be its complement. These are the empirical subsets corresponding to the events $\mathcal C$ and $\mathcal C^c$ in Section~\ref{sec:commit}. LER on committed shots counts shots with any incorrect logical observable divided by $|\mathcal I_{\mathrm{commit}}|$. The Pure backend column restricts the matched full-population backend predictions to this set; the \ours{} column uses the final accepted logical predictions, including local repair.

Deferred LER counts shots with any incorrect logical observable after decoding, divided by $|\mathcal I_{\mathrm{defer}}|$. Within each method row, the Pure backend and \ours{} columns use the same final deferred set. The Pure backend column restricts the matched full-population backend predictions to that set; the \ours{} column uses the guided backend outputs used in Tab.~\ref{tab:main}.

\paragraph{Commitment reliability.}
On the committed shots of BB72, \ours{} has $1.42\%$ LER, versus $1.99\%$ for pure BP-OSD on the same shots (Tab.~\ref{tab:branch-ler}). Compared with the matched pure backend on the same committed shots, \ours{} lowers the mean LER in 18 of the 20 code--backend configurations.

\paragraph{Guidance on deferred shots.}
Tab.~\ref{tab:branch-ler} isolates backend guidance on fixed deferred subsets. Guidance lowers the mean deferred LER for BP-OSD on six of the seven non-surface instances, for MWPM on all three surface instances, and for Relay-BP on all ten.

Accuracy gains depend jointly on commitment reliability and backend performance on the remaining deferred shots. The branch diagnostics measure commitment reliability and compare guided and unassisted backends on the same deferred shots. The overall comparisons in Tab.~\ref{tab:main} combine the commit and defer contributions, showing lower mean overall LER in all 20 code--backend configurations.

\FloatBarrier
\subsection[Sensitivity to Guidance Coefficient]{Sensitivity to Guidance Coefficient}
\label{app:beta-sensitivity}

We vary the guidance coefficient $\beta$ on the colour code with $d=11$, keeping the local repair configuration, committed outputs and final commit/defer decisions fixed. The $\beta=0$ control retains these frontend decisions and uses only physical priors in the backend, isolating the additional benefit of neural guidance on deferred shots.

\begin{figure}[htbp]
\centering
\includegraphics[width=0.88\linewidth]{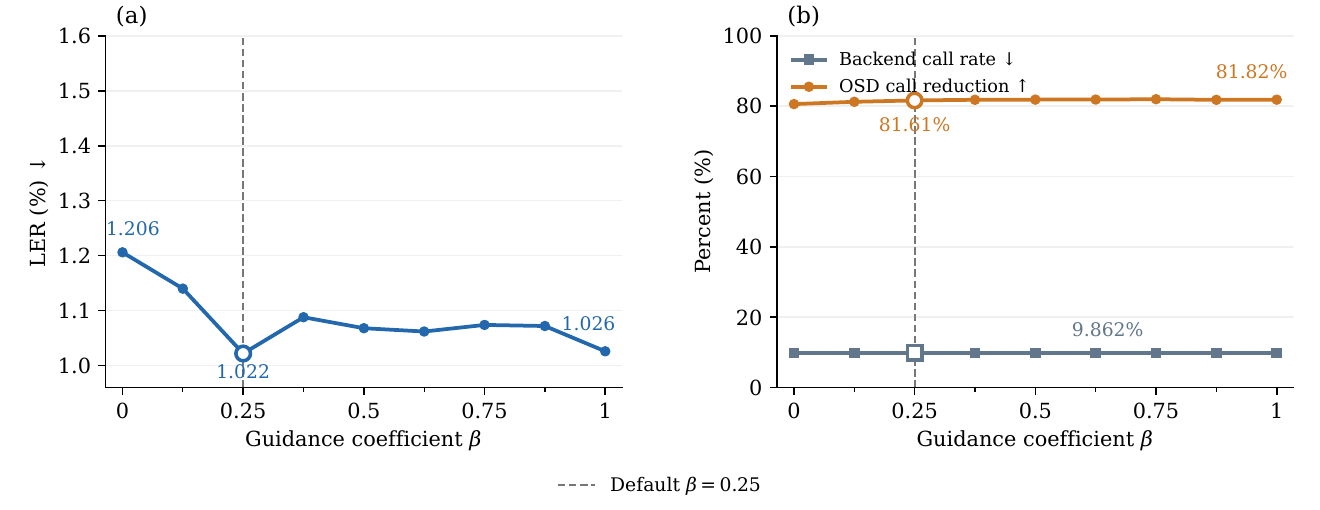}
\par
\caption{Sensitivity to the guidance coefficient on the colour code with $d=11$ at $p=0.002$, with committed outputs and routing fixed. (a) Overall LER. (b) Backend call rate and OSD call reduction relative to pure BP-OSD. The dashed line marks the default $\beta=0.25$.}
\label{fig:beta-sensitivity}

\end{figure}

Fig.~\ref{fig:beta-sensitivity} shows that increasing $\beta$ from 0 to 0.25 lowers overall LER from $1.206\%$ to $1.022\%$, a relative reduction of $15.3\%$. Across $\beta\in[0.25,1]$, LER remains between $1.022\%$ and $1.088\%$, so the LER improvement persists across this range. Over this interval, OSD call reduction lies between $81.61\%$ and $81.95\%$, whereas backend call rate stays fixed because $\beta$ does not affect the commit decision.

Most avoided OSD calls come from commits, which do not depend on $\beta$. These results support the default guidance coefficient $\beta=0.25$.

\FloatBarrier
\FloatBarrier
\begingroup
\setlength{\intextsep}{4pt plus 2pt minus 2pt}
\setlength{\abovecaptionskip}{4pt}
\section[BP-OSD Search Budget]{BP-OSD Search Budget}
\label{app:bp-osd-budget}

\begin{figure}[H]
\centering
\includegraphics[width=\linewidth]{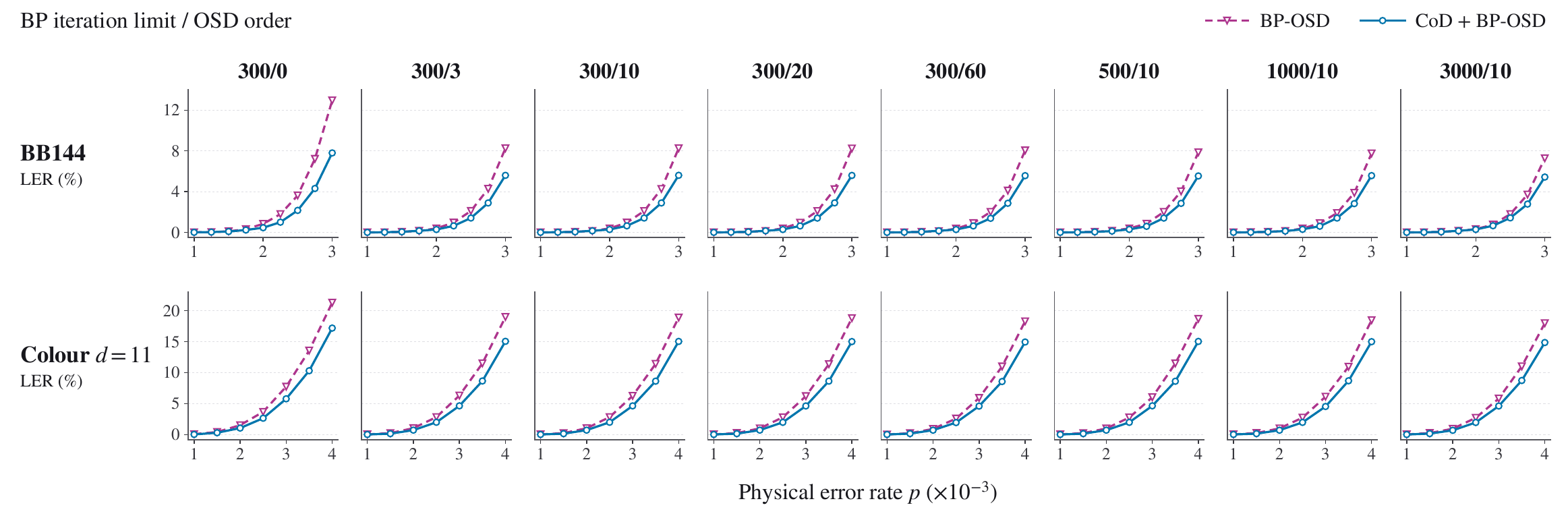}
\caption{BP-OSD search budgets on BB144 ($d=12$, $p=0.001$--$0.003$) and the colour code ($d=11$, $p=0.001$--$0.004$) under SI1000 noise. We use the same models and test shots across budgets. At each code's highest $p$, \ours{} lowered LER under all eight budgets. At 300/60, LER fell from $8.044\%$ to $5.570\%$ on BB144 and from $18.274\%$ to $14.938\%$ on the colour code.}
\label{fig:bp-osd-budget}
\end{figure}

\begin{table}[H]
\renewcommand{\arraystretch}{1.20}
\centering
\caption{LER ($\times10^{-2}$) on BB144 ($d=12$) and the colour code ($d=11$) at $p=0.002$ under SI1000 noise. $B$ denotes BP-OSD. Results are mean with std across three seeds.}
\label{tab:bp-osd-budget}
\small
\begin{tabular}{rrcccc}
\toprule
 & & \multicolumn{2}{c}{BB144} & \multicolumn{2}{c}{Colour $d=11$} \\
\cmidrule(lr){3-4}\cmidrule(lr){5-6}
BP limit & OSD order & $B$ & \ours{}+$B$ & $B$ & \ours{}+$B$ \\
\midrule
300  &  0 & 0.840 & $0.461\pm0.025$ & 1.526 & $1.059\pm0.047$ \\
300  &  3 & 0.394 & $0.284\pm0.003$ & 1.044 & $0.725\pm0.024$ \\
300  & 10 & 0.392 & $0.283\pm0.003$ & 1.030 & $0.723\pm0.022$ \\
300  & 20 & 0.394 & $0.285\pm0.004$ & 1.006 & $0.726\pm0.012$ \\
300  & 60 & 0.366 & $0.281\pm0.006$ & 0.924 & $0.714\pm0.018$ \\
500  & 10 & 0.394 & $0.295\pm0.008$ & 0.990 & $0.717\pm0.034$ \\
1000 & 10 & 0.380 & $0.301\pm0.010$ & 1.010 & $0.713\pm0.026$ \\
3000 & 10 & 0.326 & $0.288\pm0.009$ & 0.948 & $0.694\pm0.047$ \\
\bottomrule
\end{tabular}
\end{table}

\FloatBarrier
\endgroup

\Needspace{0.45\textheight}
\section[Additional Neural Decoder Comparisons]{Additional Neural Decoder Comparisons}
\label{app:neural-comparisons}

\subsection[Circuit-Level Accuracy and Network Cost]{Circuit-Level Accuracy and Network Cost}

\begin{figure}[H]
\centering
\includegraphics[width=0.82\linewidth]{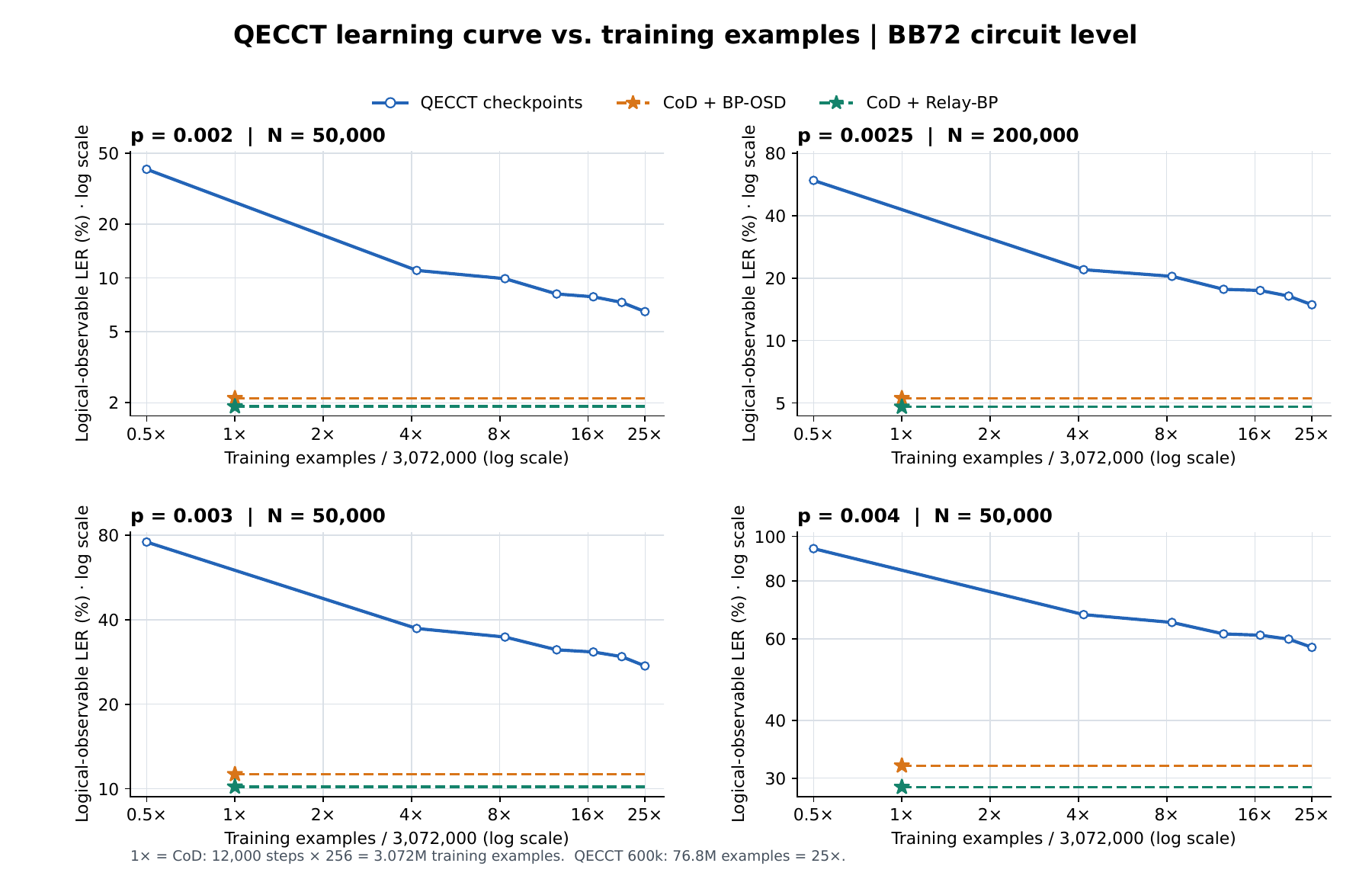}
\caption{QECCT~\citep{choukroun2024qecct} on BB72 ($d=6$) under SI1000 noise at $p\in\{0.002,0.0025,0.003,0.004\}$. QECCT used 76.8 million training samples and \ours{} used $3\times10^{6}$. At $p=0.0025$, LER was $14.89\%$ for QECCT, $5.27\%$ for \ours{}+BP-OSD and $4.79\%$ for \ours{}+Relay-BP.}
\label{fig:qecct-bb72}
\end{figure}

On the distance-11 colour code under SI1000 noise, the recurrent transformer of \citet{blue2026machine} used 19.2 times as many training samples as \ours{}. \ours{}+BP-OSD had lower LER at all seven rates ($1.06\%$ versus $15.22\%$ at $p=0.002$). On BB144, the published Blue model used 377 million training samples, about $123\times$ the training budget of \ours{}.

\begin{table}[H]
\centering
\caption{LER ($\times10^{-4}$) per shot on BB72 ($d=6$) and BB144 ($d=12$) under uniform depolarizing noise. In all four settings, \ours{}+BP-OSD had lower LER than both the published Blue result and the local BP-OSD baseline.}
\label{tab:blue-depolarizing}
\small
\begin{tabular}{lcccc}
\toprule
Code & $p$ & Blue & BP-OSD & \ours{}+BP-OSD \\
\midrule
BB72  & 0.001 & $0.7286$ & $1.060$ & $0.6600$ \\
      & 0.002 & $16.10$ & $19.30$ & $15.10$ \\
BB144 & 0.001 & $0.5200$ & $0.08220$ & $0.01370$ \\
      & 0.002 & $6.250$ & $3.600$ & $1.050$ \\
\bottomrule
\end{tabular}
\end{table}

\ours{} uses 169,154--173,570 trainable parameters. Under SI1000 noise, Blue uses $111$--$112\times$ as many on BB144 and colour $d=11$, and QECCT uses about $930\times$ as many on BB72. On surface codes under code-capacity noise, QECCT uses $7.6$--$12.5\times$ as many.

\begin{table}[H]
\centering
\caption{Mean neural GFLOPs per shot, counting two FLOPs per multiply--accumulate. The \ours{} column covers the neural pre-decoder shared by its classical backends.}
\label{tab:additional-neural-cost}
\small
\begin{tabular}{llllrr}
\toprule
Decoder & Code & Noise & $p$ & Decoder & \ours{} \\
\midrule
QECCT & BB72 & SI1000 & 0.0025 & 25.132 & 3.844 \\
Blue & BB144 & SI1000 & 0.0025 & 73.128 & 15.084 \\
Blue & BB72 & Uniform depolarizing & 0.002 & 3.156 & 4.147 \\
Blue & BB144 & Uniform depolarizing & 0.002 & 37.976 & 17.316 \\
\bottomrule
\end{tabular}
\end{table}

\FloatBarrier
\subsection[Code-Capacity Comparisons]{Code-Capacity Comparisons}

\begin{figure}[H]
\centering
\includegraphics[width=\linewidth]{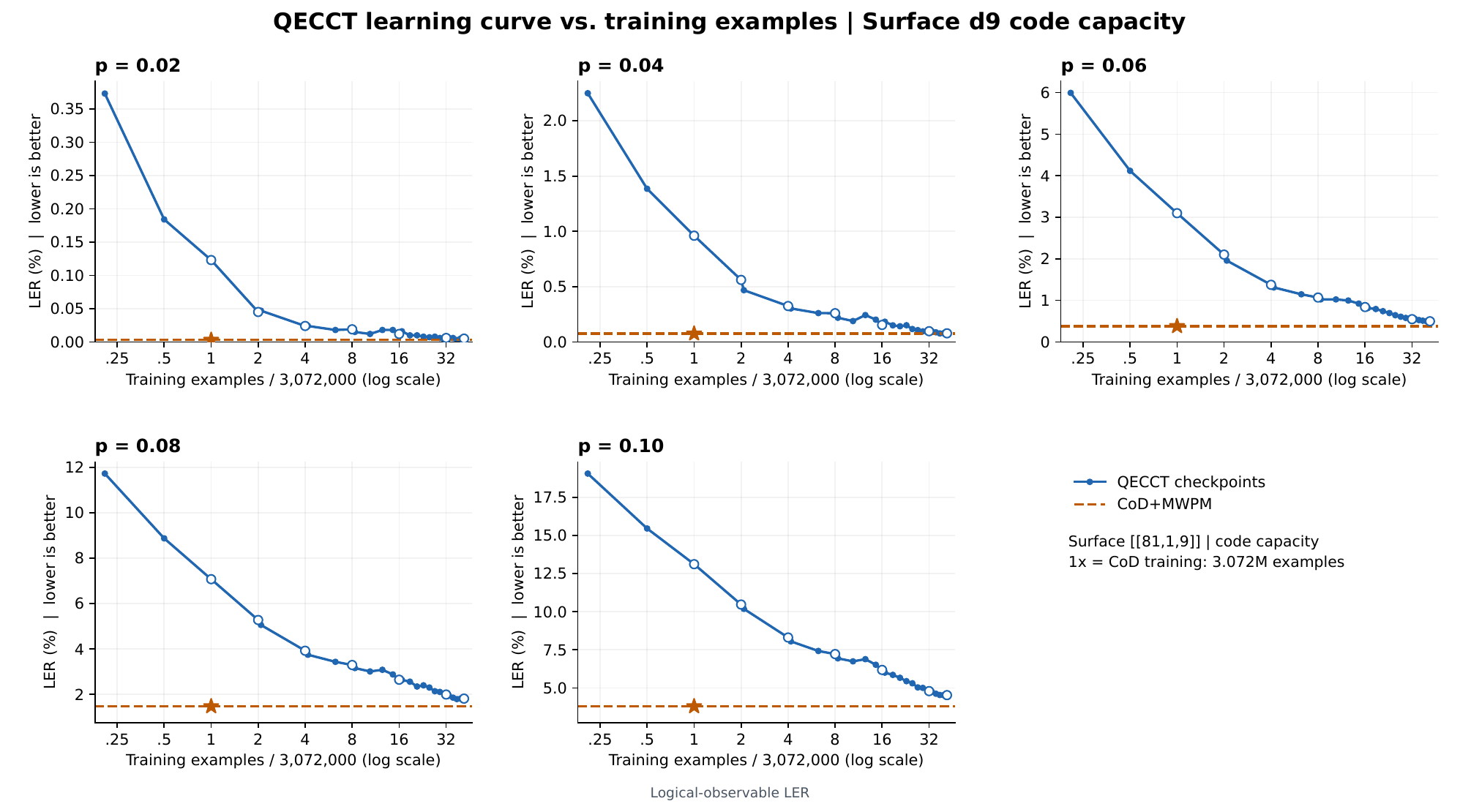}
\caption{Code-capacity learning curves on the surface code ($d=9$). With $3\times10^{6}$ training samples each, \ours{}+MWPM had lower LER than QECCT at all five rates ($p=0.02$--$0.10$). QECCT narrowed the gap as its training budget increased to 128 million samples.}
\label{fig:qecct-surface}
\end{figure}

\begin{figure}[H]
\centering
\includegraphics[width=0.95\linewidth]{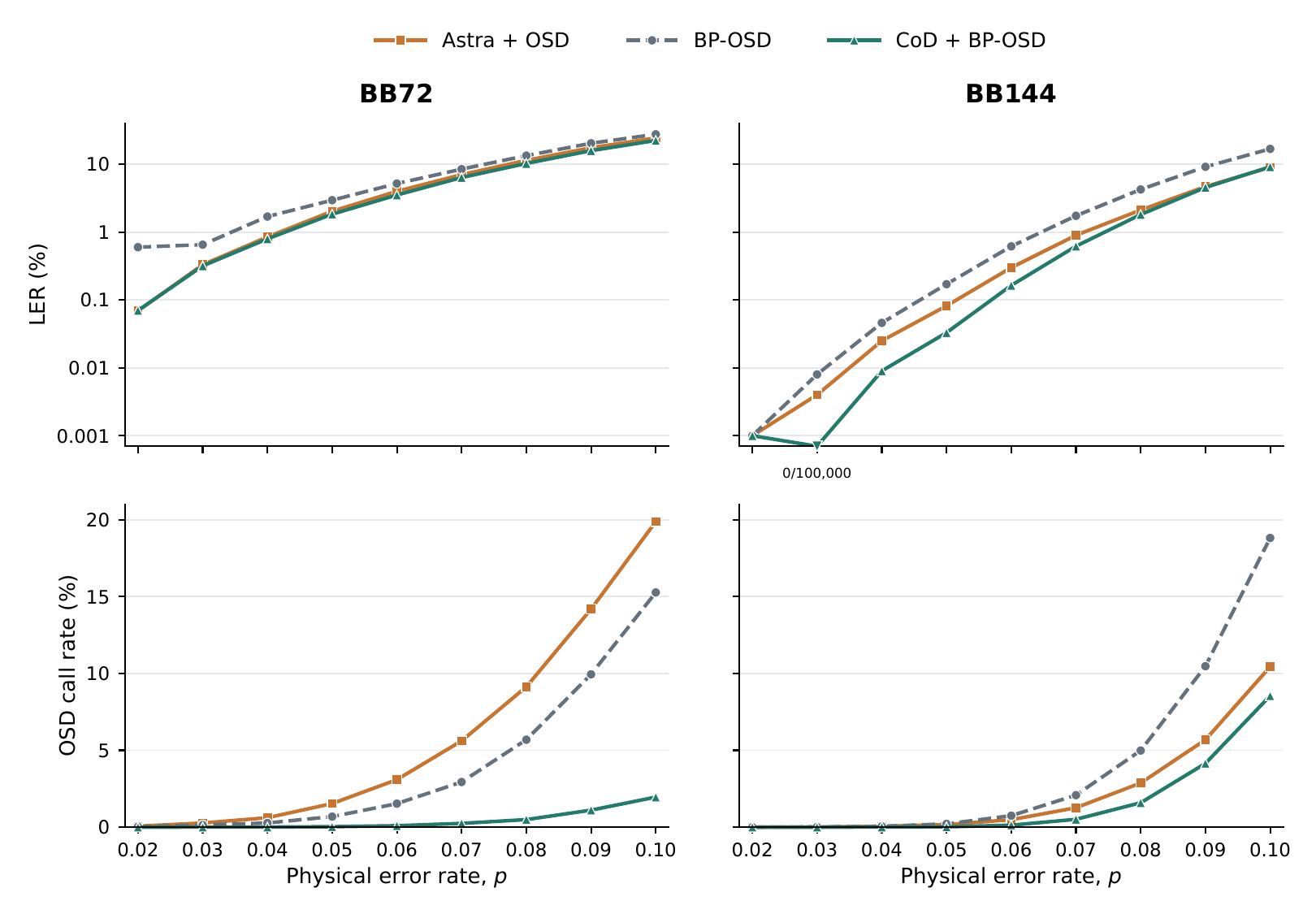}
\caption{LER and absolute OSD call rate on the same code-capacity shots for BB72 ($d=6$) and BB144 ($d=12$) at $p=0.02$--$0.10$. In the plotted BB144 run at $p=0.04$, LER was $0.009\%$ for \ours{}+BP-OSD and $0.025\%$ for Astra+OSD. On BB72 at $p=0.10$, OSD was called on about $2\%$, $20\%$ and $15\%$ of shots by \ours{}+BP-OSD, Astra+OSD and BP-OSD, respectively.}
\label{fig:astra-osd}
\end{figure}

\FloatBarrier
\Needspace{0.78\textheight}
\section[Circuit-Level Results With and Without Local Repair]{Circuit-Level Results With and Without Local Repair}
\label{app:without-local-repair}

\begin{table}[H]
\centering
\caption{Circuit-level results under SI1000 noise at $p=0.002$. Without local repair, \ours{} defers the shot directly to the guided backend whenever the neural candidate fails the syndrome check. LER is in units of $10^{-2}$. Both $\Delta$LER and OSD call reduction are relative to the corresponding pure backend. Bold marks the lowest mean LER and backend call rate and the highest mean OSD call reduction in each row. Results are mean with std across three seeds.}
\label{tab:without-local-repair}
\fontsize{8}{10}\selectfont
\setlength{\tabcolsep}{1pt}
\renewcommand{\arraystretch}{1.22}

\begin{tabular*}{\linewidth}{@{\extracolsep{\fill}}lrrrrrrrrrr@{}}
\toprule
\multicolumn{11}{@{}l}{\textbf{(a) $B$ = MWPM for surface codes and BP-OSD otherwise}}\\
\addlinespace[2pt]
& & $B$ & \multicolumn{4}{c}{\ours{} (w/o local repair) + $B$} & \multicolumn{4}{c}{\ours{} + $B$} \\
\cmidrule(lr){3-3}\cmidrule(lr){4-7}\cmidrule(l){8-11}
Code & $d$ & LER & LER & \shortstack{$\Delta$LER\\(\%)} & \shortstack{Backend call\\rate (\%) $\downarrow$} & \shortstack{OSD call\\reduction (\%) $\uparrow$} & LER & \shortstack{$\Delta$LER\\(\%)} & \shortstack{Backend call\\rate (\%) $\downarrow$} & \shortstack{OSD call\\reduction (\%) $\uparrow$} \\
\midrule
BB72 & 6 & $2.840$ & $2.259\!\pm\!0.011$ & $\downarrow20.47$ & $7.26\!\pm\!0.19$ & $68.93\!\pm\!2.02$ & $\bm{2.113\!\pm\!0.020}$ & $\downarrow25.61$ & $\bm{1.69\!\pm\!0.13}$ & $\bm{78.34\!\pm\!1.83}$ \\
BB108 & 10 & $0.960$ & $0.789\!\pm\!0.034$ & $\downarrow17.78$ & $14.98\!\pm\!0.38$ & $59.90\!\pm\!1.06$ & $\bm{0.760\!\pm\!0.032}$ & $\downarrow20.83$ & $\bm{3.68\!\pm\!0.19}$ & $\bm{65.95\!\pm\!0.76}$ \\
BB144 & 12 & $0.840$ & $0.481\!\pm\!0.017$ & $\downarrow42.78$ & $22.34\!\pm\!1.80$ & $72.21\!\pm\!1.98$ & $\bm{0.461\!\pm\!0.025}$ & $\downarrow45.08$ & $\bm{4.41\!\pm\!0.37}$ & $\bm{77.74\!\pm\!1.88}$ \\
Surface & 5 & $0.180$ & $0.164\!\pm\!0.012$ & $\downarrow8.80$ & $14.28\!\pm\!1.60$ & N/A & $\bm{0.149\!\pm\!0.004}$ & $\downarrow17.04$ & $\bm{1.64\!\pm\!0.22}$ & N/A \\
Surface & 7 & $0.048$ & $0.043\!\pm\!0.001$ & $\downarrow10.56$ & $44.40\!\pm\!3.78$ & N/A & $\bm{0.038\!\pm\!0.003}$ & $\downarrow20.28$ & $\bm{5.27\!\pm\!3.22}$ & N/A \\
Surface & 9 & $0.011$ & $\bm{0.008\!\pm\!0.000}$ & $\downarrow23.67$ & $34.85\!\pm\!0.82$ & N/A & $0.009\!\pm\!0.000$ & $\downarrow17.33$ & $\bm{4.10\!\pm\!1.37}$ & N/A \\
RQT60 & 6 & $1.648$ & $1.676\!\pm\!0.020$ & $\uparrow1.70$ & $17.09\!\pm\!2.25$ & $70.07\!\pm\!1.98$ & $\bm{1.637\!\pm\!0.031}$ & $\downarrow0.69$ & $\bm{1.41\!\pm\!0.04}$ & $\bm{94.30\!\pm\!0.27}$ \\
RQT108 & 4 & $15.314$ & $15.085\!\pm\!0.150$ & $\downarrow1.49$ & $27.08\!\pm\!1.64$ & $67.74\!\pm\!1.39$ & $\bm{14.333\!\pm\!0.039}$ & $\downarrow6.40$ & $\bm{4.79\!\pm\!0.42}$ & $\bm{88.24\!\pm\!0.80}$ \\
Colour & 5 & $2.898$ & $2.077\!\pm\!0.074$ & $\downarrow28.32$ & $7.05\!\pm\!0.86$ & $65.09\!\pm\!1.83$ & $\bm{1.775\!\pm\!0.031}$ & $\downarrow38.74$ & $\bm{0.15\!\pm\!0.07}$ & $\bm{98.72\!\pm\!0.57}$ \\
Colour & 11 & $1.526$ & $1.096\!\pm\!0.050$ & $\downarrow28.18$ & $38.97\!\pm\!0.64$ & $53.11\!\pm\!1.78$ & $\bm{1.059\!\pm\!0.047}$ & $\downarrow30.62$ & $\bm{9.60\!\pm\!0.35}$ & $\bm{82.07\!\pm\!0.83}$ \\
\bottomrule
\end{tabular*}

\vspace{9pt}
\begin{tabular*}{\linewidth}{@{\extracolsep{\fill}}lrrrrrrrr@{}}
\toprule
\multicolumn{9}{@{}l}{\textbf{(b) Relay-BP}}\\
\addlinespace[2pt]
& & Relay-BP & \multicolumn{3}{c}{\ours{} (w/o local repair) + Relay-BP} & \multicolumn{3}{c}{\ours{} + Relay-BP} \\
\cmidrule(lr){3-3}\cmidrule(lr){4-6}\cmidrule(l){7-9}
Code & $d$ & LER & LER & \shortstack{$\Delta$LER\\(\%)} & \shortstack{Backend call\\rate (\%) $\downarrow$} & LER & \shortstack{$\Delta$LER\\(\%)} & \shortstack{Backend call\\rate (\%) $\downarrow$} \\
\midrule
BB72 & 6 & $2.560$ & $1.983\!\pm\!0.009$ & $\downarrow22.53$ & $7.26\!\pm\!0.19$ & $\bm{1.927\!\pm\!0.034}$ & $\downarrow24.71$ & $\bm{1.69\!\pm\!0.13}$ \\
BB108 & 10 & $0.166$ & $0.145\!\pm\!0.008$ & $\downarrow12.45$ & $14.98\!\pm\!0.38$ & $\bm{0.113\!\pm\!0.012}$ & $\downarrow31.73$ & $\bm{3.68\!\pm\!0.19}$ \\
BB144 & 12 & $0.136$ & $0.137\!\pm\!0.010$ & $\uparrow0.98$ & $22.34\!\pm\!1.80$ & $\bm{0.110\!\pm\!0.002}$ & $\downarrow19.12$ & $\bm{4.41\!\pm\!0.37}$ \\
Surface & 5 & $0.157$ & $\bm{0.138\!\pm\!0.003}$ & $\downarrow11.89$ & $14.28\!\pm\!1.60$ & $0.139\!\pm\!0.005$ & $\downarrow11.36$ & $\bm{3.63\!\pm\!0.81}$ \\
Surface & 7 & $0.047$ & $0.045\!\pm\!0.002$ & $\downarrow3.42$ & $44.40\!\pm\!3.78$ & $\bm{0.043\!\pm\!0.001}$ & $\downarrow8.55$ & $\bm{3.34\!\pm\!0.48}$ \\
Surface & 9 & $0.030$ & $0.026\!\pm\!0.001$ & $\downarrow13.22$ & $34.85\!\pm\!0.82$ & $\bm{0.015\!\pm\!0.000}$ & $\downarrow48.54$ & $\bm{3.27\!\pm\!0.56}$ \\
RQT60 & 6 & $1.710$ & $1.691\!\pm\!0.016$ & $\downarrow1.13$ & $17.09\!\pm\!2.25$ & $\bm{1.628\!\pm\!0.004}$ & $\downarrow4.80$ & $\bm{1.41\!\pm\!0.04}$ \\
RQT108 & 4 & $16.210$ & $14.825\!\pm\!0.086$ & $\downarrow8.55$ & $27.08\!\pm\!1.64$ & $\bm{14.271\!\pm\!0.036}$ & $\downarrow11.96$ & $\bm{4.79\!\pm\!0.42}$ \\
Colour & 5 & $2.042$ & $1.773\!\pm\!0.007$ & $\downarrow13.19$ & $7.05\!\pm\!0.86$ & $\bm{1.766\!\pm\!0.028}$ & $\downarrow13.52$ & $\bm{0.15\!\pm\!0.07}$ \\
Colour & 11 & $0.714$ & $0.675\!\pm\!0.027$ & $\downarrow5.42$ & $38.97\!\pm\!0.64$ & $\bm{0.488\!\pm\!0.018}$ & $\downarrow31.65$ & $\bm{9.60\!\pm\!0.35}$ \\
\bottomrule
\end{tabular*}
\end{table}

\end{document}